%% file: main_arxiv.tex
\documentclass[numbers]{assets/matterlab}

\input{assets/shared-preamble.tex}
\renewcommand{\arraystretch}{1.0}
\usepackage{mathrsfs}
\usepackage{stfloats}

\providecommand{\KL}{D_{\mathrm{KL}}}
\providecommand{\ket}[1]{\left|#1\right\rangle}

\providecommand{\braket}[2]{\left\langle#1\middle|#2\right\rangle}
\providecommand{\MMD}{\mathrm{MMD}}

\newif\ifcombined
\combinedtrue
\ifcombined
  \usepackage{docmute}
\else
  \usepackage{xr}
\fi

\makeatletter
\renewcommand\affiliationformat[2][]{{\scriptsize $^{#1}$#2\par}}
\renewcommand\affiliation[2][]{\addtolist[#1]{#2}{\affiliationlist}{\affiliationformat}{}}
\renewcommand\contributionformat[2][]{{\footnotesize $^{#1}$#2}}
\makeatother

\hypersetup{
  pdftitle={Learning Quantum Circuit Structure for Born Machines with a Generative Transformer},
  pdfkeywords={Quantum circuit Born machine, generative quantum eigensolver, autoregressive transformer, distribution learning}
}

\title{Learning Quantum Circuit Structure for Born Machines with a Generative Transformer}

\author[a,b,c,d,\ddagger,*]{Yuma Nakamura}
\author[e,f,\ddagger,*]{Jen-Yu Chang}
\author[a,g]{Mohammad Ghazi Vakili}
\author[a,h,\|]{Kerem Berk Bozkurt}
\author[f,\|]{Nan Yow Chen}
\author[a,b,d,g,\|]{Austin H. Cheng}
\author[i,j,\|]{Qi Gao}
\author[k,\|]{Ikko Hamamura}
\author[a,b,\|]{Carlos Jimenez Zepeda}
\author[i,j,\|]{Shu Kanno}
\author[l,\|]{Hideaki Kawaguchi}
\author[i,j,\|]{Kimberlee Keithley}
\author[i,\|]{Takao Kobayashi}
\author[e,\|]{En-Jui Kuo}
\author[f,\|]{Tai-Yue Li}
\author[l,\|]{Shunya Minami}
\author[g,\|]{Yoshihiro Ogura}
\author[a,b,\|]{Manav Ramprasad}
\author[j,m,\|]{Michihiko Sugawara}
\author[l,\|]{Yohichi Suzuki}
\author[n,\|]{Shumpei Uno}
\author[a,c,g]{Varinia Bernales}
\author[a,b,c,d,g,o,p,q,r]{Al\'an Aspuru-Guzik}

\affiliation[a]{Department of Computer Science, University of Toronto, Toronto, ON, Canada}
\affiliation[b]{Vector Institute for Artificial Intelligence, Toronto, ON, Canada}
\affiliation[c]{Acceleration Consortium, Toronto, ON, Canada}
\affiliation[d]{NVIDIA, Toronto, ON, Canada}
\affiliation[e]{Department of Electrophysics, National Yang Ming Chiao Tung University, Hsinchu, Taiwan}
\affiliation[f]{National Center for High-performance Computing, National Institutes of Applied Research, Hsinchu, Taiwan}
\affiliation[g]{Department of Chemistry, University of Toronto, Toronto, ON, Canada}
\affiliation[h]{Department of Physics, University of Toronto, Toronto, ON, Canada}
\affiliation[i]{Mitsubishi Chemical Corporation, Science \& Innovation Center, Yokohama, Japan}
\affiliation[j]{Quantum Computing Center, Keio University, Yokohama, Japan}
\affiliation[k]{NVIDIA, Tokyo, Japan}
\affiliation[l]{Global R\&D Center for Business by Quantum-AI Technology, National Institute of Advanced Industrial Science and Technology (AIST), Tsukuba, Ibaraki, Japan}
\affiliation[m]{Graduate School of Science and Technology, Keio University, Yokohama, Japan}
\affiliation[n]{Informatics and Mathematics Research Institute, Mizuho Bank, Ltd., Tokyo, Japan}
\affiliation[o]{Department of Chemical Engineering \& Applied Chemistry, University of Toronto, Toronto, ON, Canada}
\affiliation[p]{Department of Materials Science \& Engineering, University of Toronto, Toronto, ON, Canada}
\affiliation[q]{Institute of Medical Science, University of Toronto, Toronto, ON, Canada}
\affiliation[r]{Canadian Institute for Advanced Research (CIFAR), Toronto, ON, Canada}

\contribution[\ddagger]{These authors contributed equally to this work.}
\contribution[\|]{These authors contributed equally and are listed alphabetically.}
\contribution[*]{Corresponding authors.}

\abstract{A quantum circuit Born machine (QCBM) is a quantum circuit whose measurement outcomes follow a target probability distribution, so that each measurement yields one sample. Standard QCBMs fix the circuit structure by hand and tune only the rotation angles by gradient descent. The structure is therefore never optimised, and training is exposed to barren plateaus. Here we adapt the generative quantum eigensolver (GQE), in which a transformer writes a circuit as a sequence of (Pauli operator, rotation angle) tokens, from energy minimisation to distribution matching. The resulting model, G-QCBM, keeps this transformer but trains it differently. It stores the best circuits found so far in a replay buffer and learns to imitate them, weighting each circuit by how closely it matches the target distribution. We test G-QCBM on four continuous target distributions (Gaussian, bimodal, exponential, and log-normal) at 20 qubits, where every target has about one million ($2^{20}$) entries to match. Trained on the Kullback--Leibler (KL) divergence, it reaches a KL 14--300 times lower than the conventional variational QCBM trained on either KL or the maximum mean discrepancy (MMD), while using 2.2--3.1 times fewer CX gates. The advantage does not carry over to structured discrete targets (GHZ, Bars-and-Stripes, Dicke states), where the variational QCBM outperforms G-QCBM even when G-QCBM is given the target's symmetry as an inductive bias. These results suggest that GQE-style circuit generators are better suited to targets whose probability is spread smoothly over many basis states than to targets concentrated on a few symmetry-constrained states.}

\date{\today}
\correspondence{\email{yuma.nakamura@mail.utoronto.ca} and\newline \email{leo07010.sc14@nycu.edu.tw}}
\metadata[Code]{\url{https://github.com/the-matter-lab/GQCBM}}

\begin{document}

\maketitle

\begin{figure*}[t]
  \centering
  \includegraphics[width=\textwidth]{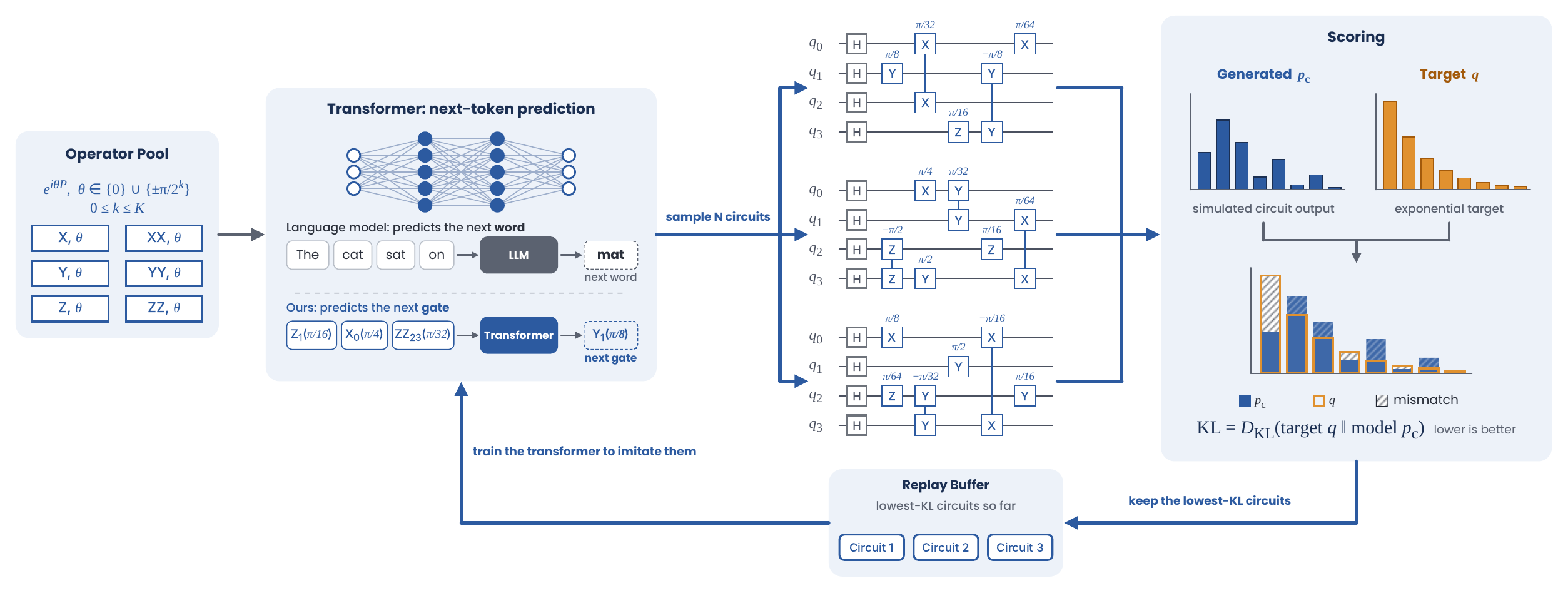}
  \caption{\textbf{G-QCBM training loop.}
    A transformer language model writes each quantum circuit as a sequence of gate tokens;
    each token is a Pauli rotation whose angle comes from a fixed, log-spaced set, so the circuit has no
    continuous parameters to tune by gradient descent.
    Every generated circuit is simulated, and its output distribution is compared with the target
    by the Kullback--Leibler (KL) divergence (lower is better).
    The lowest-KL circuits found so far are kept in a replay buffer, and the transformer is trained to make
    them more likely, each weighted by its absolute KL at a temperature $T_t$ that tightens as the best KL improves.
    Unlike GQE~\cite{nakaji2024}, which minimises an energy and (in its GRPO variant) weights circuits
    relative to the others in the same batch, the target here is a probability distribution.}
  \label{fig:pipeline}
\end{figure*}

\section{Introduction}\label{sec:intro}

A quantum circuit Born machine (QCBM)~\cite{liu2018,benedetti2019,coyle2020} is a quantum circuit trained so that its measurement outcomes, which follow the Born rule~\cite{born1926}, reproduce a given target probability distribution. Each measurement draws one exact sample from the circuit's output distribution, so a QCBM is a generative model, and it can represent distributions that are believed to be hard to sample classically~\cite{coyle2020}. Building a QCBM is one instance of a general problem in near-term quantum computing, which is to find a circuit that minimises a task-specific cost. Whether the objective is a molecular ground-state energy~\cite{peruzzo2014,kandala2017}, a classification margin~\cite{havlicek2019}, or a statistical divergence between probability distributions~\cite{liu2018,benedetti2019,lloyd2018}, the practitioner must choose a circuit architecture, assign initial parameters, and navigate a high-dimensional optimisation landscape, all under the hardware constraints of noisy intermediate-scale quantum (NISQ) devices. The dominant paradigm, variational quantum algorithms (VQAs), addresses this by fixing a parameterised ansatz and optimising only the continuous rotation angles through hybrid quantum--classical loops~\cite{cerezo2021vqa}. This strategy has produced proof-of-concept results across quantum chemistry~\cite{peruzzo2014}, combinatorial optimisation~\cite{farhi2014}, and machine learning~\cite{mitarai2018,benedetti2019pqc,schuld2021,abbas2021}, but it embeds a fundamental asymmetry in which the discrete circuit structure is frozen before training begins while only the continuous parameters are learned.

This asymmetry creates two failure modes that jointly limit the scalability of VQAs. If the chosen ansatz is too shallow, the target state lies outside the circuit's reachable set and no amount of parameter tuning can recover it. If too deep, the gradients become exponentially small in the qubit count (the barren-plateau phenomenon~\cite{mcclean2018}), and the cost-function dependence of this effect further constrains practical ansatz design~\cite{cerezo2021,holmes2022}. Because of this expressibility--trainability trade-off~\cite{sim2019}, the ansatz is in practice usually chosen by trial and error. This bottleneck is not specific to any single application; it afflicts the quantum circuit Born machine (QCBM) for distribution learning~\cite{liu2018,coyle2020}, variational eigensolvers for chemistry~\cite{kandala2017,grimsley2019}, and quantum approximate optimisation for combinatorics~\cite{farhi2014} alike.

\emph{Automated quantum circuit design} aims to learn both the gate structure and the parameters within a single optimisation loop. Quantum architecture search (QAS) explores the combinatorial space of circuit topologies through evolutionary~\cite{rattew2020}, differentiable~\cite{du2022,ostaszewski2021}, neural-predictor~\cite{he2024,zhang2021qas}, and reinforcement-learning~\cite{kuo2021,fosel2021,patel2024} approaches~\cite{martyniuk2024}. These methods demonstrate that learning circuit structure is feasible, but they typically decouple structure search from parameter optimisation, requiring an expensive inner loop of continuous-parameter training for each candidate architecture. More recently, diffusion models have been applied to circuit synthesis~\cite{furrutter2024,tang2025diffusion} and large language models (LLMs) have been fine-tuned to emit circuit descriptions~\cite{jern2025}. However, these approaches need large pretraining corpora, are restricted to a fixed qubit count, or still choose gates and angles separately.

The generative quantum eigensolver (GQE) of Nakaji \emph{et al.}~\cite{nakaji2024} casts circuit design as autoregressive sequence generation: a transformer emits gate tokens, each jointly encoding a Pauli operator and a rotation angle from a log-spaced angle vocabulary, and is trained on the evaluated energies of its circuits, either by logit matching or by Group Relative Policy Optimization (GRPO)~\cite{shao2024}, which normalises the energies within each batch. Because the trainable parameters reside in the classical transformer, GQE does not use gradients with respect to circuit parameters, the setting in which McClean \emph{et al.}~\cite{mcclean2018} characterised barren plateaus, although it has not been proven to be free of them. Only the scalar reward encodes the task. GQE has been applied to molecular Hamiltonians, where it surpasses coupled-cluster accuracy for the nitrogen molecule~\cite{nakaji2024}, and to combinatorial optimisation~\cite{minami2025}, but not yet to distribution matching.

We extend GQE from energy minimisation to the QCBM problem. Beyond sampling, QCBMs serve as building blocks for generative modelling~\cite{liu2018}, quantum machine learning~\cite{biamonte2017,carleo2019}, and financial Monte Carlo estimation~\cite{lloyd2018}. We call the resulting model G-QCBM. It retains the joint (Pauli operator, rotation angle) vocabulary of GQE and adds two refinements (Fig.~\ref{fig:pipeline} and Methods~\ref{sec:methods}). One is a \emph{buffer-weighted imitation} loss over a sorted replay buffer of the best circuits found so far, which weights each circuit by its absolute Kullback--Leibler (KL) divergence from the target rather than by its reward normalised within the batch. Distribution matching needs this weighting because random circuits have similar KL early in training. Weights normalised within the batch then amplify small, noisy differences, and the policy collapses onto a single circuit (Supplementary Sec.~\ref{sec:supp_grpo}). Unlike the logit-matching loss of GQE, which regresses the summed token logits of a circuit onto its energy, this loss imitates the buffer circuits with weights that depend on their scores and gives almost no weight to poor circuits. The other is an \emph{adaptive temperature}, tied to the lowest KL in the buffer, that sets how strongly the loss favours the best circuits; it replaces GQE's preset inverse-temperature rule and follows the KL as it falls by three orders of magnitude during training, without manual tuning.

We benchmark G-QCBM against a variational QCBM with a fixed layered ansatz (V-QCBM), trained on KL or on the maximum mean discrepancy (MMD)~\cite{liu2018,benedetti2019}, on four continuous target families (single-mode Gaussian, bimodal Gaussian~\cite{liu2018}, exponential, and log-normal) at $n\in\{10,15,20\}$ qubits, and on three structured discrete targets: GHZ and Bars-and-Stripes~\cite{benedetti2019}, and the Dicke-state~\cite{dicke1954} cardinality-constrained target of Gili \emph{et al.}~\cite{gili2023qcbm}. At $n{=}20$, G-QCBM trained on KL reaches $\KL{=}0.0028$--$0.044$ on the four continuous targets, against $0.54$--$0.95$ for V-QCBM trained on either objective, with $2.2$--$3.1\times$ fewer CX gates than V-QCBM trained on KL (Table~\ref{tab:continuous}, Fig.~\ref{fig:cx_vs_kl}). On the structured discrete targets the outcome is target-dependent: V-QCBM, which receives no target-specific inductive bias, matches or beats G-QCBM on five of the six targets (Table~\ref{tab:discrete}).

\section{Results}\label{sec:results}
\begin{figure*}[t]
\centering
\includegraphics[width=\textwidth]{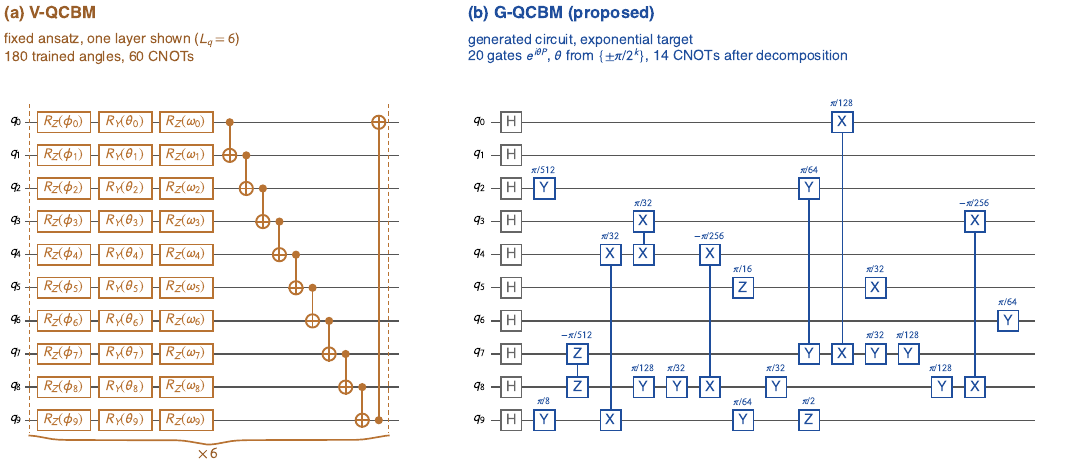}
\caption{\textbf{Circuits of the two model classes for the 10-qubit exponential target.} (a) V-QCBM: a fixed ansatz of $L_q$ identical layers, each an $R_Z R_Y R_Z$ rotation on every qubit followed by a ring of nearest-neighbour CNOTs; all angles are trained by gradient descent. (b) G-QCBM: a Hadamard layer followed by gates $e^{i\theta P}$ that the transformer emits one at a time, with $P$ a single-qubit ($X$, $Y$, $Z$) or two-qubit ($XX$, $YY$, $ZZ$) Pauli operator and $\theta\in\{0\}\cup\{\pm\pi/2^{k} : 0\le k\le 9\}$; no circuit parameter is trained by gradient. The circuit shown is the lowest-$\KL$ circuit found during G-QCBM training, whose $\KL{=}0.0011$ is the value reported in Table~\ref{tab:continuous}.}
\label{fig:circuits}
\end{figure*}

\begin{table*}[t]
\centering
\caption{\textbf{G-QCBM+KL reaches the lowest $\KL$ in 10 of 12 cells, and its lead grows with qubit count.}
Each entry is the $\KL(\mathrm{target}\,\|\,\mathrm{model})$ of one model class (G-QCBM or V-QCBM) trained
under one objective: the lowest $\KL$ reached in the KL columns, and the $\KL$ of the lowest-MMD model in the MMD columns.
Lower is better, and bold marks the best per row. MMD-trained
models are scored in $\KL$ so that all four columns share one metric. V-QCBM+MMD is best only for the
bimodal and log-normal targets at $n{=}10$. At $n{=}20$ both V-QCBM baselines remain above
$\KL{=}0.5$ on every target, whereas G-QCBM+KL stays below $0.05$. $\ddagger$, $\S$: $n{=}20$ runs
that use multi-cycle training (Methods~\ref{par:multicycle}); $\S$ runs received roughly half the
G-QCBM+KL iteration budget. Per-cell settings are listed in Supplementary
Table~\ref{tab:per_experiment}.}
\label{tab:continuous}
\resizebox{\textwidth}{!}{%
\begin{tabular}{lccccc}
\toprule
Target & $n$ & G-QCBM+KL ($\KL$) & G-QCBM+MMD ($\KL$) & V-QCBM+KL ($\KL$) & V-QCBM+MMD ($\KL$) \\
\midrule
Gaussian    & 10 & $\mathbf{0.0064}$ & $0.0335$            & $0.1277$            & $0.0126$          \\
Gaussian    & 15 & $\mathbf{0.0055}$ & $0.0511$            & $0.3884$            & $0.0121$          \\
Gaussian    & 20 & $\mathbf{0.0093}$ & $0.2193^{\S}$       & $0.5367$  & $0.6095^{\ddagger}$ \\
\addlinespace
Bimodal     & 10 & $0.0045$          & $0.0385$            & $0.1798$            & $\mathbf{0.0023}$ \\
Bimodal     & 15 & $\mathbf{0.0110}$ & $0.0515$            & $0.5379$            & $0.0430$          \\
Bimodal     & 20 & $\mathbf{0.0028}$ & $0.5430^{\S}$       & $0.5727$  & $0.5798^{\ddagger}$ \\
\addlinespace
Exponential & 10 & $\mathbf{0.0011}$ & $0.0076$            & $0.0244$            & $0.0080$          \\
Exponential & 15 & $\mathbf{0.0021}$ & $0.0129$            & $0.8100$            & $0.0025$          \\
Exponential & 20 & $\mathbf{0.0031}$ & $0.8077^{\S}$       & $0.9222$  & $0.9527^{\ddagger}$ \\
\addlinespace
Log-normal  & 10 & $0.0271$          & $0.0503$            & $0.1885$            & $\mathbf{0.0227}$ \\
Log-normal  & 15 & $\mathbf{0.0409}$ & $0.3708$            & $0.6425$            & $0.0629$          \\
Log-normal  & 20 & $\mathbf{0.0441}$ & $0.1865^{\S}$       & $0.6016$  & $0.6475^{\ddagger}$ \\
\bottomrule
\end{tabular}%
}
\end{table*}
We compare G-QCBM with the conventional variational QCBM (V-QCBM)~\cite{liu2018,benedetti2019}, a fixed stack of $L_q$ layers in which each layer applies $R_Z R_Y R_Z$ rotations to every qubit followed by a ring of nearest-neighbour CNOTs, and whose angles are trained by gradient descent (Fig.~\ref{fig:circuits}a). G-QCBM instead builds each circuit autoregressively, one gate at a time, choosing both the Pauli operator and its angle from a discrete vocabulary, so its structure differs from target to target (Fig.~\ref{fig:circuits}b). Each model class is trained on one of two objectives, KL or MMD, which gives four combinations (G-QCBM+KL, G-QCBM+MMD, V-QCBM+KL and V-QCBM+MMD). Three choices keep the comparison fair. First, every model is scored by the same quantity, $\KL(\mathrm{target}\,\|\,\mathrm{model})$, computed exactly from the full state vector, whichever objective it was trained on. Differences between columns therefore reflect the search method and the training objective, not the scoring. Second, V-QCBM+KL is trained with the exact KL gradient, and both baselines train until the loss plateaus. Third, all CX counts follow one compilation rule (Methods~\ref{sec:methods_baseline}). As a control, the best of up to $10^{4}$ random circuits drawn from the G-QCBM vocabulary has a $28$--$43\times$ higher $\KL$ than the trained model on the Gaussian target at $n\le 15$ (Supplementary Sec.~\ref{sec:abl_random}), so the results do not come from a favourable operator pool. Sections~\ref{sec:res_cont} and~\ref{sec:res_cx} cover the continuous targets, and Sec.~\ref{sec:res_disc_summary} the structured discrete targets.

\subsection{G-QCBM+KL reproduces continuous targets best, and its lead grows with qubit count}\label{sec:res_cont}

Table~\ref{tab:continuous} reports the converged $\KL$ on the four continuous targets at $n\in\{10,15,20\}$.
The lead of G-QCBM+KL over both baselines grows with qubit count. At $n{=}10$ G-QCBM+KL is best on the Gaussian and exponential targets, and V-QCBM+MMD is best on the bimodal and log-normal targets. At $n{=}15$ G-QCBM+KL is
best on all four targets. At $n{=}20$ it is best on every target by one to two orders of magnitude, reaching $\KL{=}0.0028$--$0.0441$, whereas both V-QCBM baselines remain at $\KL{=}0.54$--$0.95$. Both baselines are trainable at this size, V-QCBM+MMD through the exact $O(n_s\log n_s)$ MMD evaluator and multi-cycle training (Methods~\ref{par:multicycle}), so the gap does not come from a baseline that failed to train.

\begin{figure*}[t]
\centering
\includegraphics[width=0.92\textwidth]{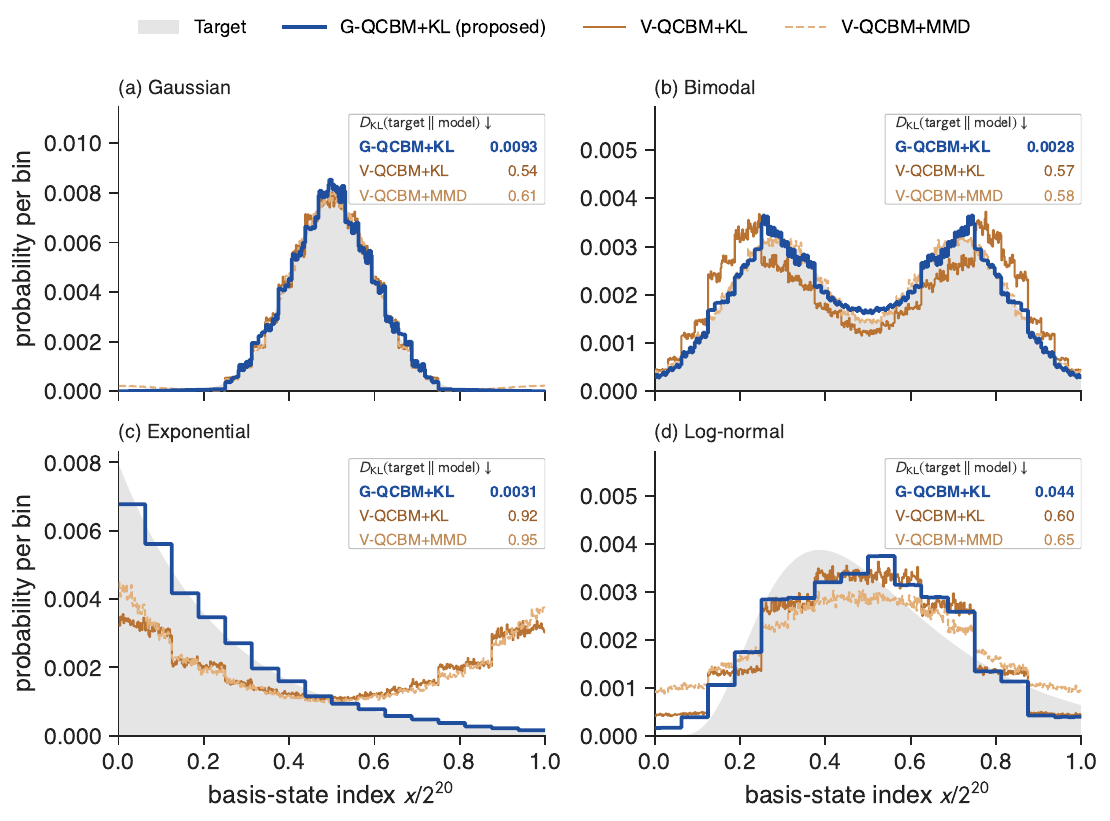}
\caption{\textbf{At $n{=}20$, G-QCBM+KL fits all four continuous targets with a $\KL$ 14--300$\times$ lower than either V-QCBM baseline.} Target and learned distributions for the four continuous targets at $n{=}20$: (a) Gaussian, (b) bimodal, (c) exponential, (d) log-normal ($2^{20}{=}1{,}048{,}576$ basis states, summed into 512 bins of $2{,}048$ states for display). Light-grey fill: target; dark blue (thick): G-QCBM+KL; dark orange: V-QCBM+KL; light orange (dashed): V-QCBM+MMD. The box in each panel gives the Kullback--Leibler divergence $\KL(q\|p)$, which measures how much the learned distribution $p$ differs from the target $q$: it is zero only when the two are identical, and lower is better. It is computed on the full, unbinned distribution. On (a) and (b) both baselines follow the target at this binning; most of their $\KL$ comes from state-to-state fluctuations within bins ($95$--$100\%$ on the bimodal target), which the binning hides. On (c) and (d) both baselines also misplace mass between bins. In (c) the G-QCBM+KL distribution is uniform within each block of $2^{16}$ consecutive basis states, so the exponential profile is carried by the 4 most significant qubits and appears as 16 flat steps. In (d) the steps are flat only at the resolution of this figure. Supplementary Sec.~\ref{sec:supp_steps} explains both.}
\label{fig:bimodal20_3way}
  \end{figure*}

Fig.~\ref{fig:bimodal20_3way} shows where the baselines' $\KL$ comes from at $n{=}20$ by overlaying the full $2^{20}$-state distributions of the three models on each target. On the Gaussian and bimodal targets both V-QCBM baselines follow the target at the resolution of the figure; their $\KL$ of $0.54$--$0.61$ comes instead from state-to-state fluctuations within each displayed bin, which account for $95$--$100\%$ of it on the bimodal target. On the exponential and log-normal targets the baselines also misplace mass at the bin level; on the exponential target, for example, their probability rises again toward large $x$, where the target decays. The same overlay at $n{=}10$ and $15$, where the gap is narrower, is
given in Supplementary Fig.~\ref{fig:supp_exp10_bars}. 

Trained on MMD instead of KL, G-QCBM falls behind V-QCBM+MMD at small $n$ but overtakes it at $n{=}20$. G-QCBM+MMD, which uses the same discrete-token architecture and replay buffer as G-QCBM+KL, never matches G-QCBM+KL, but it beats V-QCBM+KL in all 12 target and qubit-count cells of Table~\ref{tab:continuous}. Against V-QCBM+MMD the comparison reverses with $n$. V-QCBM+MMD wins on three of four targets at $n{=}10$ and on all four at $n{=}15$, whereas G-QCBM+MMD wins on all four at $n{=}20$ with roughly half the iteration budget (Table~\ref{tab:continuous} caption). The G-QCBM+MMD runs in Table~\ref{tab:continuous} use the default
adaptive temperature (Eq.~\eqref{eq:adaptive_T}, with the buffer-best
$\MMD^2$ in place of $\KL^{\star}$), under which $T$ remains at
$T_{\min}$ for MMD-scale losses, so the imitation weights are close
to uniform. Rescaling the temperature to the MMD range (Methods~\ref{sec:methods})
is a direct route to further improvement, which we leave to future work.

\subsection{At 20 qubits G-QCBM+KL also uses fewer CX gates}\label{sec:res_cx}

\begin{figure}[!htb]
\centering
\includegraphics[width=\linewidth]{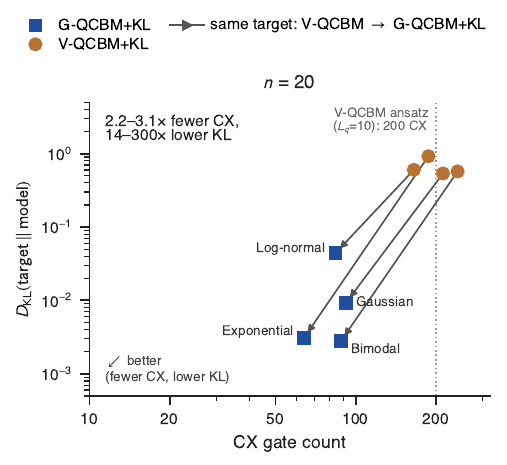}
\caption{\textbf{At $n{=}20$, G-QCBM+KL reaches $14$--$300\times$ lower $\KL$ than V-QCBM+KL with $2.2$--$3.1\times$ fewer CX gates.}
Each arrow joins V-QCBM+KL, the stronger baseline in every $n{=}20$ cell, to G-QCBM+KL on the same target (values as in Table~\ref{tab:continuous}).
The V-QCBM points are offset horizontally for legibility; all lie at $200$ CX (dotted line, $L_q{=}10$).
CX counts are analytic, with each Pauli rotation decomposed into a CX ladder.
$n{=}10$ and $15$: Supplementary Fig.~\ref{fig:supp_cx_pairs_n10_n15}; discrete targets: Supplementary Fig.~\ref{fig:supp_cx_discrete}.}
\label{fig:cx_vs_kl}
\end{figure}

Figure~\ref{fig:cx_vs_kl} compares, for each continuous target at $n{=}20$,
the CX-gate count and $\KL$ of G-QCBM+KL with those of V-QCBM+KL,
the stronger baseline in every $n{=}20$ cell. G-QCBM+KL uses $2.2$--$3.1\times$
fewer CX gates ($64$--$92$ against $200$) and reaches $14$--$300\times$ lower $\KL$.
At $n{=}10$ and $15$ (Supplementary Fig.~\ref{fig:supp_cx_pairs_n10_n15}) the two
use similar CX counts; G-QCBM+KL has the lower $\KL$ on all four targets at
$n{=}15$ and on two of four at $n{=}10$, where V-QCBM+MMD is lower on the
bimodal and log-normal targets.

\subsection{Limitation on structured discrete targets, where the variational QCBM performs better}\label{sec:res_disc_summary}

The continuous benchmark above establishes G-QCBM+KL as the strongest
method we tested at $n{\ge}15$ on smooth targets. On structurally
constrained discrete targets (GHZ-$n$, Bars-and-Stripes (BAS),
and Dicke states $D^{n}_{k}$; definitions in Methods) this advantage does not carry over,
and Table~\ref{tab:discrete} marks where it ends. On the four harder
targets the default G-QCBM stalls at $\KL\gtrsim 0.85$, so we give
G-QCBM alone an inductive bias that matches the target's symmetry, namely a
Hamming-distance MMD kernel for GHZ-10 (matching its $Z_2$ bit-flip
symmetry), a permutation-symmetric SUM operator pool for the Dicke
targets (matching their $S_n$ symmetry), and a row/column-symmetric
SUM pool for $3{\times}3$ BAS (matching its $S_R\times S_C$ symmetry);
full definitions are in Supplementary Sec.~\ref{sec:supp_discrete}.
V-QCBM receives no such inductive bias. Table~\ref{tab:discrete} reports the
lowest $\KL$ and compiled CX count for six representative targets;
per-target distribution overlays and the discrete CX-versus-$\KL$
Pareto plot are in Supplementary Sec.~\ref{sec:supp_discrete}.

\begin{table*}[b]
\centering
\caption{\textbf{On structured discrete targets G-QCBM does not keep its advantage, and V-QCBM matches or beats it on five of six targets without any target-specific inductive bias.}
$\KL$ (as in Table~\ref{tab:continuous}: lowest $\KL$ for the KL columns, $\KL$ of the lowest-MMD model for the MMD columns; lower is better; bold: best per row, including ties) and compiled CX count for three target families, each at two sizes.
On four of these targets the default G-QCBM stalls at $\KL\gtrsim 0.85$, so G-QCBM alone was given the target's symmetry as an inductive bias (third column), shared by both G-QCBM columns.
V-QCBM uses the same layered ansatz and the same index-distance MMD kernel on every row.
On GHZ-10 the inductive bias changes only the MMD kernel, and no G-QCBM+KL run on this target trained successfully (--).
$\sim 0$: $|\KL|<10^{-6}$.
$\ddagger$: not converged; training stopped before its step target, and the value is from the last saved checkpoint.
$\S$: G-QCBM+MMD under the default adaptive temperature (Eq.~\eqref{eq:adaptive_T}), which leaves the imitation weights nearly uniform for MMD-scale losses, so these values are not conclusive about the MMD objective.
Per-row settings are given in Supplementary Sec.~\ref{sec:supp_discrete} and Table~\ref{tab:per_experiment}.}
\label{tab:discrete}
\resizebox{\textwidth}{!}{%
\begin{tabular}{llccccccccc}
\toprule
\multirow{2}{*}{Target} & \multirow{2}{*}{$n$} & \multirow{2}{*}{Inductive bias given to G-QCBM}
 & \multicolumn{2}{c}{G-QCBM+KL} & \multicolumn{2}{c}{G-QCBM+MMD}
 & \multicolumn{2}{c}{V-QCBM+KL} & \multicolumn{2}{c}{V-QCBM+MMD} \\
\cmidrule(lr){4-5}\cmidrule(lr){6-7}\cmidrule(lr){8-9}\cmidrule(lr){10-11}
 & & & $\KL$ & CX & $\KL$ & CX & $\KL$ & CX & $\KL$ & CX \\
\midrule
GHZ-5            & 5  & none                         & $\mathbf{\sim 0}$ & $30$ & $\mathbf{\sim 0}$ & $26$ & $\mathbf{\sim 0}$ & $20$ & $0.0001$ & $20$ \\
GHZ-10           & 10 & Hamming-distance MMD kernel  & -- & -- & $0.0018$ & $52$ & $\mathbf{\sim 0}$ & $60$ & $0.0005^{\ddagger}$ & $60$ \\
\addlinespace
Dicke $D^{5}_{2}$  & 5  & permutation-symmetric pool & $0.0069$ & $280$ & $0.5320^{\S}$ & $260$ & $\mathbf{\sim 0}$ & $20$ & $0.0025$ & $20$ \\
Dicke $D^{10}_{5}$ & 10 & permutation-symmetric pool & $\mathbf{0.0351}$ & $1620$ & $0.7701^{\S}$ & $1620$ & $0.692$ & $60$ & $0.768^{\ddagger}$ & $60$ \\
\addlinespace
BAS $2{\times}2$ & 4  & none                         & $0.0003$ & $26$ & $0.1318$ & $26$ & $\mathbf{\sim 0}$ & $16$ & $0.0004$ & $16$ \\
BAS $3{\times}3$ & 9  & row/column-symmetric pool    & $0.0430$ & $270$ & $1.7803^{\S}$ & $380$ & $0.0115$ & $54$ & $\mathbf{0.0024}^{\ddagger}$ & $54$ \\
\bottomrule
\end{tabular}%
}
\end{table*}

Among these targets G-QCBM+KL clearly wins only on the 10-qubit Dicke state $D^{10}_{5}$. There its $\KL{=}0.035$ is $20$--$22\times$ lower than that of V-QCBM+KL ($0.69$) and V-QCBM+MMD ($0.77$), but it uses $27\times$ more CX gates ($1620$ against $60$). On the other three targets where default G-QCBM stalls at $\KL\gtrsim 0.85$ (GHZ-10, $D^{5}_{2}$ and BAS-$3{\times}3$), both V-QCBM baselines reach a lower $\KL$ than either G-QCBM column with their default ansatz, even though only G-QCBM is given the target's symmetry as an inductive bias. V-QCBM+KL reaches $\KL{\approx}0$ on
GHZ-10 and $D^{5}_{2}$ and $\KL{=}0.0115$ on BAS-$3{\times}3$, and
V-QCBM+MMD reaches $0.0005$--$0.0025$ (not converged on GHZ-10 and
BAS-$3{\times}3$, $\ddagger$), at a lower CX cost than G-QCBM+KL on BAS-$3{\times}3$
(54 vs.\ 270) and a slightly higher one than G-QCBM+MMD on GHZ-10 (60 vs.\ 52).
V-QCBM+KL also reaches $\KL{\approx}0$ on BAS-$2{\times}2$, below
G-QCBM+KL's $0.0003$. On BAS-$2{\times}2$ and the three symmetric-pool targets, G-QCBM+MMD
is worse than G-QCBM+KL by 1--3 orders
of magnitude, including on $D^{5}_{2}$ and BAS-$3{\times}3$ where it
uses the identical target-symmetry-aware pool as the G-QCBM+KL column.
The $D^{5}_{2}$, $D^{10}_{5}$ and BAS-$3{\times}3$ G-QCBM+MMD runs ($\S$ in Table~\ref{tab:discrete}) use
the default adaptive temperature (Eq.~\eqref{eq:adaptive_T}), under which
$T$ remains at $T_{\min}$ for MMD-scale losses and the imitation
weights are close to uniform; the GHZ-5, BAS-$2{\times}2$ and GHZ-10
runs use the rescaled rule of Methods~\ref{sec:methods}.
Rescaling the temperature on the three symmetric-pool rows is a direct
route to further improvement, which we leave to future work.

\section{Discussion}\label{sec:discussion}

The GQE framework, developed for Hamiltonian ground states, also works for distribution matching, and learning the circuit structure is what separates G-QCBM from the variational baseline at $n{=}20$. Both V-QCBM baselines follow the coarse shape of the Gaussian and bimodal targets, yet most of their $\KL$ comes from fluctuations between neighbouring basis states within each displayed bin (Fig.~\ref{fig:bimodal20_3way}). A fixed ring ansatz with $L_q{=}10$ layers, trained until its loss plateaus under either objective, does not remove these fluctuations, whereas G-QCBM+KL selects its gates for each target and reaches a $\KL$ 14--300 times lower with 2.2--3.1 times fewer CX gates. These results do not tell whether the fixed ansatz cannot represent the targets at this size or cannot be trained to them.

The advantage also grows with system size. From $n{=}10$ to $n{=}20$ the $\KL$ of G-QCBM+KL stays within a factor of three of its $n{=}10$ value on every continuous target, whereas the $\KL$ of V-QCBM rises 3--38 times under KL and 29--250 times under MMD (Table~\ref{tab:continuous}).

The comparison accounts for gate cost. On every $n{=}20$ continuous target G-QCBM+KL uses at most $92$ CX gates, against the $200$ CX gates required by the $L_q{=}10$ V-QCBM+KL ansatz (Fig.~\ref{fig:cx_vs_kl}). At $n{=}15$ the CX counts of G-QCBM+KL and V-QCBM are similar, and G-QCBM+KL uses more CX gates than V-QCBM on the Gaussian and log-normal targets (Supplementary Fig.~\ref{fig:supp_cx_pairs_n10_n15}), so its $n{=}15$ advantage is in $\KL$ rather than in gate count. Both baselines are also trained at full size, because an exact MMD evaluator that uses the translation invariance of our kernels removes the $8.8$\,TB memory bottleneck of the dense kernel matrix (Methods~\ref{sec:methods}).

\subsection{What G-QCBM changes in GQE}
Two design choices separate our setup from the original Nakaji \emph{et al.}~\cite{nakaji2024} GQE for Hamiltonian problems and from concurrent reinforcement-learning approaches for circuit synthesis~\cite{fosel2021,patel2024,he2024,jern2025}. The buffer-weighted imitation loss weights each buffer circuit by its absolute KL rather than by its reward normalised within the batch. In our early prototyping on distribution-matching targets, GRPO training collapsed onto a single circuit, which the buffer-weighted imitation loss avoided (Supplementary Sec.~\ref{sec:supp_grpo}); we have not tested whether this occurs for Hamiltonian objectives. The adaptive temperature schedule $T = \max(\tfrac{1}{2}\KL^{\star}, T_{\min})$ removes manual hyperparameter tuning and accommodates the wide range of KL scales we encounter ($\KL \sim 5$ early in training to $\KL \sim 0.005$ at convergence). We expect both design choices to transfer back to Hamiltonian-objective GQE.

\subsection{Limitations and outlook}
Four limitations apply. First, all results use exact state-vector simulation, in which every training step evaluates $\KL$ or $\MMD^2$ from all $2^n$ model probabilities. The cost of a step therefore grows exponentially with $n$, and the largest systems we trained have $n{=}20$ qubits. On hardware only measurement samples are available, and $\KL$ cannot be estimated from samples, whereas MMD can~\cite{liu2018}. G-QCBM+MMD beats V-QCBM+KL in all 12 continuous cells but trails V-QCBM+MMD in seven of eight cells at $n\le 15$, so closing that gap is the first step toward hardware experiments. One identified cause is the adaptive temperature, which leaves the imitation weights nearly uniform at MMD scale (Sec.~\ref{sec:res_cont}). Second, V-QCBM+MMD at $n{=}20$ uses a shorter multi-cycle protocol than at $n\le 15$, because the host memory of large-$n$ CUDA-Q circuit evaluation grows with wall-clock time (Table~\ref{tab:continuous}, $\ddagger$; Methods~\ref{par:multicycle}), so a larger budget could tighten this baseline. V-QCBM+KL, which runs the full $4{,}000$-step protocol at $n{=}20$, still remains at $\KL\!\ge\!0.54$ (Supplementary Sec.~\ref{sec:abl_budget}), against G-QCBM+KL's $\KL\!\le\!0.044$ on every $n{=}20$ target. Third, the $n{=}20$ operator-budget sweep is non-monotonic in $G$ under a single-shot $3{,}000$-iteration protocol (Supplementary Sec.~\ref{sec:abl_ngates}). We recover the reported KL with multi-cycle training (Methods~\ref{par:multicycle}), but its stopping rule (less than $1\%$ improvement over a full cycle) is a heuristic, and a principled convergence criterion remains an open question. Fourth, the discrete angle alphabet trades precision for vocabulary size, and a continuous-angle refinement head that reads the model's discrete output and predicts a small additive correction is a natural follow-up direction.

Beyond these limitations, our results bear on which problems suit GQE-style methods. G-QCBM uses the same kind of generator as GQE, an autoregressive transformer over gate tokens, but a different objective. This generator fitted smooth targets well but trailed the variational baseline on structured discrete targets, even when its operator pool or MMD kernel matched the target's symmetry (Sec.~\ref{sec:res_disc_summary}). GQE's performance may therefore also depend on how the target state is structured in the computational basis, and symmetry-matched operator pools are worth testing there. Testing this on ground-state energy problems, where the target state also carries amplitude signs that a probability distribution does not, is left to future work.

\section{Conclusions}\label{sec:conclusions}
Learning the circuit structure together with its angles lets a quantum circuit Born machine reproduce smooth target distributions on 20 qubits, where every target distribution has about one million ($2^{20}$) entries to match. On all four continuous targets (Gaussian, bimodal, exponential, and log-normal) at this size, G-QCBM+KL reaches a KL divergence 14--300 times lower than the conventional variational QCBM trained on either objective, while using 2.2--3.1 times fewer CX gates. G-QCBM keeps the transformer and the (Pauli operator, rotation angle) vocabulary of GQE unchanged. What adapts it from energies to distributions is the training scheme, namely a KL or MMD reward and a replay buffer that weights each circuit by its score at an adaptive temperature. Because the generator needs no task-specific architecture, G-QCBM offers a starting point for automated circuit design in quantum generative modelling and in other tasks whose circuits can be scored by a single number. The main step toward hardware is training from measurement samples. KL cannot be estimated from samples, whereas MMD can, but G-QCBM+MMD still trails V-QCBM+MMD on seven of eight targets at $n\le 15$, even with exact MMD values. Hardware experiments therefore need a training scheme that is robust to shot noise, in particular a temperature rule scaled to MMD values and a replay buffer that periodically re-evaluates its circuits, so that circuits that looked good only by sampling luck are removed. Structured discrete targets remain a separate open problem. Candidate remedies are building the target's symmetry into the vocabulary tokens, adding a small continuous correction to each chosen angle, and curriculum learning with coarse-to-fine binning.

\section{Methods}\label{sec:methods}

\subsection{Joint (Pauli operator, angle) discrete vocabulary}

We construct a circuit as an ordered sequence of $G$ Pauli rotations $U(\bm{\theta}) = \prod_{g=1}^{G} \exp(i\theta_g\,P_g)$, where each $P_g$ is drawn from a fixed operator pool and each $\theta_g$ from a discrete angle alphabet. The pool $\mathcal{P}$ contains $3n$ single-qubit Pauli operators ($X_j, Y_j, Z_j$ for $j=0,\dots,n-1$, with qubits numbered from 0 as in the figures) and $3\binom{n}{2}$ matched two-body operators ($X_iX_j, Y_iY_j, Z_iZ_j$ for all qubit pairs $(i,j)$), giving $|\mathcal{P}| = 3n + 3\binom{n}{2}$ in total. Following the GQE construction~\cite{nakaji2024}, we use a log-spaced angle alphabet $\mathcal{A}_K = \{\pm \pi/2^k : k=0,\dots,K\} \cup \{0\}$, which contains $|\mathcal{A}_K| = 2K+3$ values. With $K=9$, the smallest non-zero rotation is $\pm 0.35^{\circ}$; several early exploratory small-$n$ runs and the $n{=}10$ log-normal and $n{=}15$ Gaussian cells of Table~\ref{tab:continuous} used $K=12$ ($\pm 0.04^{\circ}$) instead (per-experiment values in Supplementary Table~\ref{tab:per_experiment}). Each token in our vocabulary corresponds to a $(P,\theta)$ pair, plus a single beginning-of-sequence symbol, so that $|\mathcal{V}| = |\mathcal{P}|\cdot|\mathcal{A}_K| + 1$. The token-to-pair mapping is the standard division-modulo decomposition: token id $t \in \{1,\dots,|\mathcal{V}|-1\}$ decodes to operator index $\lfloor (t-1)/|\mathcal{A}_K| \rfloor$ and angle index $(t-1) \bmod |\mathcal{A}_K|$.

\subsection{Autoregressive policy}

A causal transformer encoder of depth $L$ with embedding width $d$ models the policy $\pi_\phi(t_g \mid t_{<g}) = \mathrm{softmax}(\bm{w}^\top \bm{h}_{g-1})$, where $t_0$ is the beginning-of-sequence symbol, $\bm{h}_{g-1}$ is the transformer's hidden state at position $g-1$, and $\bm{w}$ is the output projection. We use learned token and positional embeddings, GELU activation, pre-LayerNorm, and a single output projection of dimension $|\mathcal{V}|-1$. Across eleven of the twelve continuous-benchmark configurations of Table~\ref{tab:continuous} we use $L=4$, $d=128$, and 4 attention heads, yielding 1.69--4.20M parameters (smallest at $n{=}10$ exponential, largest at $n{=}20$); the $n{=}10$ log-normal cell instead uses $L=6$, $d=384$, 8 heads (14.09M parameters), an artifact of that checkpoint predating the shared configuration that was not re-run for this submission. A circuit $c = (t_1,\dots,t_G)$ is sampled autoregressively at temperature $\tau$, fixed at $\tau=1.0$ during training and $\tau=0.3$ at evaluation.

\subsection{Training objectives: KL and MMD}

For each sampled circuit, we construct $\ket{\psi_c} = U(\bm{\theta}_c)\,H^{\otimes n}\ket{0}^{\otimes n}$ on a CUDA-Q full-state-vector simulator (an initial Hadamard layer prepares the uniform superposition before the Pauli-rotation sequence; without it, purely $Z$-type rotation sequences would leave $\ket{0}^{\otimes n}$ invariant), evaluate the Born distribution $p_c(x) = |\braket{x}{\psi_c}|^2$, and compute the Kullback--Leibler divergence of the model from the prescribed target $q$, $\KL(\mathrm{target}\,\|\,\mathrm{model})$:
\begin{equation}
\KL(q \,\|\, p_c) = \sum_{x:\,q(x)>0} q(x)\,\log\frac{q(x)}{p_c(x)+\varepsilon},
\label{eq:kl}
\end{equation}
with $\varepsilon = 10^{-10}$. The second objective is the multi-bandwidth squared maximum mean discrepancy (MMD) with RBF kernel
\begin{equation}
\MMD^2(q, p_c) = (q-p_c)^\top \mathbf{K} (q-p_c),\quad \mathbf{K}_{xy} = \sum_{\sigma\in S} e^{-(x-y)^2/(2\sigma^2)},
\label{eq:mmd}
\end{equation}
where $S$ is a problem-specific bandwidth set and $\mathbf{K}$ denotes the kernel matrix (bold, to distinguish it from the angle-alphabet exponent $K$).

The two objectives play different roles in the two model classes. In G-QCBM the objective scores every sampled circuit, which orders the replay buffer and sets the weight $w_c$ of each circuit in the buffer-weighted imitation loss below; the reward is therefore $r(c)=-\KL(q\,\|\,p_c)$ for G-QCBM+KL and $r(c)=-\MMD^2(q,p_c)$ for G-QCBM+MMD. V-QCBM minimises the same objective over its continuous angles by gradient descent. Table~\ref{tab:kl_vs_mmd} compares what the two objectives require of the model and how they behave. The main difference is model access. MMD can be estimated from measurement samples alone~\cite{liu2018}, which makes it usable on hardware, whereas KL needs every model probability $p(x)$ and is therefore computed from the full state vector in our simulations.

\begin{table*}[t]
\centering
\caption{\textbf{The two training objectives.} $q$: target distribution; $p$: model (Born) distribution over the $2^n$ basis states. FFT/WHT: exact evaluation of $\MMD^2$ with the fast Fourier transform (FFT) or the Walsh--Hadamard transform (WHT), which never forms the dense kernel matrix (Methods~\ref{sec:methods_fastmmd}).}
\label{tab:kl_vs_mmd}
\small\setlength{\tabcolsep}{4pt}\renewcommand{\arraystretch}{1.1}
\begin{tabular}{@{}>{\raggedright\arraybackslash}p{0.20\textwidth}>{\raggedright\arraybackslash}p{0.38\textwidth}>{\raggedright\arraybackslash}p{0.38\textwidth}@{}}
\toprule
 & $\KL(\mathrm{target}\,\|\,\mathrm{model})$ & $\MMD^2(\mathrm{target},\mathrm{model})$ \\
\midrule
\multicolumn{3}{@{}l}{Model access} \\
\quad Samples only & Not sufficient; needs each $p(x)$ explicitly & Sufficient \\
\quad All $2^n$ $p(x)$ & One pass over $2^n$ values & Dense kernel: $8.8$\,TB at $n{=}20$; FFT/WHT: tens of MB \\
$p{\to}0$ where $q{>}0$ & Diverges (capped by $\varepsilon$) & Stays bounded \\
Free choices & $\varepsilon$ only & Kernel, bandwidth set $S$ \\
Typical scale & $10^{-3}$--$1$ & $\ll T_{\min}=0.01$ \\
\bottomrule
\end{tabular}
\end{table*}

\subsubsection{Exact MMD at scale via translation-invariant kernels}\label{sec:methods_fastmmd}
Naively evaluating Eq.~\eqref{eq:mmd} requires forming the dense $n_s\times n_s$ kernel matrix $\mathbf{K}$, which is infeasible at $n{=}20$ ($n_s{=}2^{20}$, $\sim 8.8$\,TB in double precision); this is why exact-state-vector MMD evaluation (as opposed to the shot-based sample estimators standard in the QCBM literature~\cite{liu2018}, whose cost is independent of $n_s$) is restricted to $n{\le}15$ in our own earlier protocol. We observe that every kernel geometry we use is translation-invariant: the index kernel of Eq.~\eqref{eq:mmd} satisfies $\mathbf{K}_{xy}=f(x-y)$, and the Hamming/grid-structured kernels used on symmetry-aware discrete targets (Supplementary Sec.~\ref{sec:supp_discrete}) satisfy $\mathbf{K}_{xy}=f(x\oplus y)$. This means $\MMD^2(q,p_c) = e^\top \mathbf{K} e$ (with $e=q-p_c$) never requires forming $\mathbf{K}$ explicitly: for the index kernel, $\mathbf{K}e$ is a linear convolution of $e$ against the length-$(2n_s{-}1)$ kernel vector $f$, computed via the fast Fourier transform; for the Hamming/grid kernels, $\mathbf{K}e$ is a convolution on the Boolean cube $\{0,1\}^n$, diagonalised by the Walsh--Hadamard transform. Both transforms are textbook tools; the contribution here is their application to make the exact-MMD baseline trainable at $n{=}20$. Both routes are $O(n_s\log n_s)$ time and $O(n_s)$ memory, reducing peak memory at $n{=}20$ from $\sim 8.8$\,TB to tens of MB. We validate the fast evaluator against the dense computation at $n\le 10$, where both are tractable, obtaining agreement at floating-point precision ($\sim 10^{-16}$ relative error) across all three kernel geometries before using the fast evaluator to report V-QCBM+MMD at $n{=}20$ in Table~\ref{tab:continuous}.

\subsection{Replay buffer and training loss}

Trained circuits are stored in a finite-capacity buffer $\mathcal{B}$ of size $B_{\max}=1000$, sorted by KL ascending. At each training step, we sample $N$ new circuits, append them to $\mathcal{B}$, and truncate to the top-$B_{\max}$. We then draw a uniform mini-batch $\mathcal{M}\subset\mathcal{B}$ of size $|\mathcal{M}|=64$ and minimise the buffer-weighted imitation loss
\begin{equation}
\mathcal{L}_{\mathrm{imit}}(\phi) = -\sum_{c\in\mathcal{M}} w_c \,\log P_\phi(c) \;-\; \beta\,H_\phi(\mathcal{M}),
\label{eq:lm_loss}
\end{equation}
with weights $w_c = \exp(-\KL(c)/T) / \sum_{c'\in\mathcal{M}}\exp(-\KL(c')/T)$. Here $H_\phi(\mathcal{M})$ is the mean per-position policy entropy on $\mathcal{M}$ and $\beta$ is an entropy regularisation coefficient (default $\beta=0.02$; the $n{=}15$ Gaussian cell of Table~\ref{tab:continuous} uses $\beta=0.05$, the optimum of a 5-qubit sweep (Supplementary Sec.~\ref{sec:abl_beta}), and the $n{=}10$ log-normal cell uses $\beta=0.01$; other runs are summarised in Supplementary Table~\ref{tab:per_experiment}).

\subsection{Adaptive temperature schedule}

The weight temperature $T$ is updated each step according to
\begin{equation}
T_t = \max\big(\tfrac{1}{2}\,\KL^{\star}(t),\,T_{\min}\big),
\label{eq:adaptive_T}
\end{equation}
where $\KL^{\star}(t) = \min_{c\in\mathcal{B}} \KL(q\,\|\,p_c)$ is the best KL in the current buffer and $T_{\min} = 0.01$. Equivalently, while $\KL^{\star}(t) > 2T_{\min}$ the weight gap between the buffer's best and second-best circuits is held approximately constant: a circuit with KL twice the current best receives weight $\exp(-2) \approx 0.14$ relative to the best. Once $\KL^{\star}(t) \le 2T_{\min}$, $T$ stays at $T_{\min}$ and the weights flatten, although KL differences of $10^{-3}$--$10^{-2}$ near convergence still give non-uniform weights. Under the MMD loss, where scores are far below $T_{\min}$, this rule keeps $T$ at $T_{\min}$ throughout training. Some MMD-trained runs therefore use a rescaled rule, $T_t=\max\big(0.5\,\sigma_s(t),\,10^{-6}\big)$, where $\sigma_s(t)$ is the standard deviation of the MMD$^{2}$ values of the $N$ circuits sampled at step $t$; Sec.~\ref{sec:res_disc_summary} lists which.

\subsection{Optimiser and training schedule}

We use AdamW with learning rate $3\times 10^{-4}$, weight decay $10^{-4}$, and gradient norm clipping at $1.0$. Each training step samples $N \in \{20, 30, 50\}$ circuits depending on the target (Supplementary Table~\ref{tab:per_experiment}; $N$ is swept from $10$ to $100$ in the sample-size ablation of Supplementary Fig.~\ref{fig:nsweep}); the step then evaluates KL, updates the buffer, samples a buffer mini-batch, and applies one gradient step. Single runs train for 1{,}500--8{,}000 steps; the $n{=}20$ runs use multi-cycle training (below). The reported G-QCBM $\KL$ is the lowest $\KL$ of any circuit sampled during training or in a final low-temperature batch (Supplementary Sec.~\ref{sec:selection}), not an average over circuits sampled from the trained policy. Total training cost is dominated by CUDA-Q simulation rather than transformer forward/backward passes. At $n{=}15$ a step takes a median of $1.3$--$1.6$\,s on one NVIDIA H200 for $N{=}10$--$20$, rising to $3.2$\,s at $N{=}100$.

\subsubsection{Multi-cycle training}\label{par:multicycle}
At $n{=}20$, the host-memory footprint of CUDA-Q circuit evaluation grows with wall-clock time, so a single job cannot train to convergence. All $n{=}20$ runs in Table~\ref{tab:continuous} except V-QCBM+KL therefore use \emph{multi-cycle training}: training proceeds in successive cycles, each run as a fresh process with a fixed iteration budget, and each cycle resumes from the model parameters saved by the previous cycle (for G-QCBM, the transformer weights, with the best circuit found so far re-inserted into an otherwise empty replay buffer; for V-QCBM, the circuit parameters). Optimiser state is reinitialised at the start of every cycle. Training stops once a full cycle improves the running-best objective by less than $1\%$ relative to the previous cycle, or when a preset maximum number of cycles is reached. Because the replay buffer and optimiser state are reset between cycles, multi-cycle training is not equivalent to a single run of the same total length. V-QCBM+KL at $n{=}20$ instead runs the single-trajectory $4{,}000$-step protocol used at $n\le 15$. For V-QCBM+MMD, the $n{=}20$ cycles use a constant learning rate of $0.1$ and $20$ steps each, whereas at $n\le 15$ V-QCBM+MMD trains in $200$--$300$-step segments with a learning rate starting at $0.05$. Multi-cycle training also extends the training horizon: on the single-mode Gaussian at $n{=}20$, single-shot $3{,}000$-iteration runs are non-monotonic in the operator budget $G$, whereas multi-cycle training at $G{=}50$ reaches $\KL{=}0.0093$, $19\times$ below the single-shot run at the same budget (Supplementary Sec.~\ref{sec:abl_ngates}).

\subsection{Variational QCBM baseline and gate counting}\label{sec:methods_baseline}

V-QCBM+KL is trained with the exact gradient of $\KL$, $\nabla_\theta\KL = -\sum_x q(x)\,\nabla_\theta p_\theta(x)/p_\theta(x)$, where each $\nabla_\theta p_\theta(x)$ is obtained by the parameter-shift rule. Both baselines are trained until the loss plateaus (Supplementary Table~\ref{tab:per_experiment}). The layer count $L_q$ is fixed for each objective and qubit count rather than selected. V-QCBM+KL uses $L_q=6$, $8$ and $10$ at $n=10$, $15$ and $20$, and V-QCBM+MMD uses $L_q=4$ at $n\le 15$ and $L_q=10$ at $n=20$. On the discrete targets of Table~\ref{tab:discrete}, $L_q=4$ for $n\le 5$ and $L_q=6$ otherwise. Unless stated otherwise, G-QCBM uses its default $1{+}2$-body Pauli pool.

All gate counts use one Pauli-ladder decomposition into the native gate set $\{R_x, R_y, R_z, \mathrm{CX}\}$. An exponentiated $w$-body Pauli operator $\exp(i\theta P)$ contributes $2(w-1)$ CX gates and compiled depth $2w-1$. The V-QCBM ansatz is decomposed in the same way, with each layer contributing $n$ CX gates from the ring and three single-qubit rotations per qubit.

\subsection{Target distributions}

We evaluate target distributions $q$ on $n_s = 2^n$ basis states, indexed by integer $x\in\{0,\dots,n_s-1\}$: four continuous families (the columns of Table~\ref{tab:continuous}) and the structured discrete families deferred to Supplementary Sec.~\ref{sec:supp_discrete}. \emph{Single-mode Gaussian:} $q(x) \propto \exp(-(x-c)^2 / 2\sigma^2)$. \emph{Bimodal Gaussian:} sum of two Gaussians with peaks at $c_1 = (2/7)n_s$, $c_2 = (5/7)n_s$, $\sigma = n_s/8$, following Liu and Wang~\cite{liu2018}. \emph{Exponential:} $q(x) \propto \exp(-x/(0.25\,n_s))$. \emph{Log-normal:} $q(x) \propto t^{-1}\exp\!\big(-(\ln t - \mu)^2/2\sigma^2\big)$ with $t=(x+1)/n_s$, $\mu=-0.7$, $\sigma=0.5$. \emph{GHZ-state distribution:} the computational-basis distribution of the $n$-qubit GHZ state $(\ket{0}^{\otimes n}+\ket{1}^{\otimes n})/\sqrt{2}$, i.e.\ $q(0) = q(n_s-1) = 1/2$, zero elsewhere. \emph{Bars and Stripes:} for an $\sqrt{n}\times\sqrt{n}$ grid, valid patterns are images whose rows or whose columns are uniformly coloured; $q$ is uniform over the $2^{\sqrt{n}+1}-2$ valid patterns (the six $2{\times}2$ patterns are drawn in Supplementary Fig.~\ref{fig:supp_dist_bas4_4q}b). \emph{Dicke state $D^{n}_{k}$:} $q$ is uniform over the $\binom{n}{k}$ basis states with exactly $k$ ones; e.g.\ $D^{5}_{2}$ puts $1/10$ on each of the ten 5-bit strings with two 1s, such as $\ket{11000}$ and $\ket{00110}$. All targets are normalised to sum to one.

\subsection{Implementation and reproducibility}

The model is implemented in PyTorch 2.
Quantum simulation uses CUDA-Q~\cite{cudaq} with its GPU back-end (\texttt{nvidia, fp64}, falling back to \texttt{qpp-cpu}).
All experiments except the exact-gradient V-QCBM+KL baselines run on a single NVIDIA H200 GPU. Those baselines were run with CUDA-Q~0.16. Random seeds are set explicitly to $42$ (PyTorch and NumPy for G-QCBM; NumPy for the V-QCBM initialisation), and every value in Tables~\ref{tab:continuous} and~\ref{tab:discrete} was obtained at this seed. Code, training scripts, and saved checkpoints are released at \url{https://github.com/the-matter-lab/GQCBM}. Default hyperparameter values are listed in Supplementary Table~\ref{tab:hyperparams}, and the settings of each experiment in Supplementary Table~\ref{tab:per_experiment}.


\section*{Author contributions}
Conceptualisation: Y.N., J.-Y.C., M.G.V.; Data curation: Y.N., J.-Y.C., M.G.V.; Formal analysis: Y.N., J.-Y.C., I.H., E.-J.K.; Funding acquisition: Q.G., Y.S., V.B., A.A.-G.; Investigation: Y.N., J.-Y.C., K.B.B., A.H.C., C.J.Z., M.R.; Methodology: Y.N., J.-Y.C., M.G.V., A.H.C., S.K., K.K., T.K., S.M.; Project administration: Y.N., H.K., Y.O.; Resources: N.Y.C., T.-Y.L., S.M., Y.S., V.B., A.A.-G.; Software: Y.N., J.-Y.C., M.G.V., K.B.B., I.H., M.S., S.U.; Supervision: Q.G., S.K., H.K., K.K., T.K., E.-J.K., Y.O., M.S., S.U., V.B., A.A.-G.; Validation: Y.N., J.-Y.C., K.B.B., N.Y.C., C.J.Z., T.-Y.L., M.R.; Visualisation: Y.N., J.-Y.C., K.B.B.; Writing -- original draft: Y.N., J.-Y.C.; Writing -- review and editing: all authors.

\section*{Conflicts of interest}
The authors declare no competing interests.

\section*{Data availability}
Data, model checkpoints, training logs and code used in this study will be made publicly available at \url{https://github.com/the-matter-lab/GQCBM} and \url{https://huggingface.co/the-matter-lab/GQCBM}. Upon acceptance, a manuscript-specific release will be archived on Zenodo, and its digital object identifier will be added to this statement before publication.

\section*{Code availability}
The training and evaluation code will be made publicly available at \url{https://github.com/the-matter-lab/GQCBM} under the MIT licence upon acceptance, together with the Zenodo release described above.

\section*{Acknowledgements}
A part of this work was performed for Council for Science, Technology and Innovation (CSTI), Cross-ministerial Strategic Innovation Promotion Program (SIP), ``Promoting the application of advanced quantum technology platforms to social issues'' (Funding agency: QST). Some of the computations were performed using the high-performance computing (HPC) system NAYUTA of Mitsubishi Chemical Corporation (MCC). ``NAYUTA'' is an alias for the MCC HPC system and is not the name of a product or service provided by MCC. Some of the results presented in this paper were obtained using AIST G-QuAT's ABCI-Q.

Y.N. gratefully acknowledges support from the NSERC CREATE for Accelerated Discovery (AccelD) training program hosted by the Acceleration Consortium (Grant \#596133-2025) and was partially supported through a collaborative partnership with Moderna Inc. A.A.-G. thanks Anders G. Fr\o{}seth for his generous support. A.A.-G. also acknowledges the generous support of Natural Resources Canada and the Canada 150 Research Chairs program. This research is part of the University of Toronto's Acceleration Consortium, which receives funding from the CFREF-2022-00042 Canada First Research Excellence Fund.

{
\small
\bibliography{references}
\bibliographystyle{assets/plainnat}
}

\ifcombined
  \clearpage
  \renewcommand{\bibliography}[1]{}
  \renewcommand{\bibliographystyle}[1]{}%
  \renewcommand{\tableofcontents}{}
  \setcounter{section}{0}\setcounter{figure}{0}\setcounter{table}{0}\setcounter{equation}{0}%
  \renewcommand{\thesection}{S\arabic{section}}\renewcommand{\theHsection}{S\arabic{section}}%
  \renewcommand{\thesubsection}{S\arabic{section}.\arabic{subsection}}\renewcommand{\theHsubsection}{S\arabic{section}.\arabic{subsection}}%
  \renewcommand{\thetable}{S\arabic{table}}\renewcommand{\theHtable}{S\arabic{table}}%
  \renewcommand{\thefigure}{S\arabic{figure}}\renewcommand{\theHfigure}{S\arabic{figure}}%
  \renewcommand{\theequation}{S\arabic{equation}}\renewcommand{\theHequation}{S\arabic{equation}}%
  \setcounter{secnumdepth}{3}%

\input{arxiv/supplemental_arxiv}

\fi

\end{document}

%% file: assets/shared-preamble.tex
\usepackage{microtype}
\usepackage{graphicx}
\usepackage{booktabs}
\usepackage{float}
\usepackage{xurl}
\usepackage{hyperref}
\usepackage{titlesec}

\usepackage{amsmath}
\usepackage{amssymb}
\usepackage{mathtools}
\usepackage{amsthm}
\usepackage{bm}

\usepackage[noabbrev,nameinlink]{cleveref}

\input{assets/math_commands}

\usepackage{orcidlink}
\usepackage{comment}
\usepackage[version=4]{mhchem}
\usepackage{longtable}
\usepackage{array}
\renewcommand{\arraystretch}{1.7}
\usepackage{multirow}           
\usepackage{amsfonts}           
\usepackage{nicefrac}
\usepackage{duckuments}         
\usepackage{thmtools,thm-restate}
\usepackage{enumitem}
\usepackage{xcolor,colortbl}
\usepackage{tikz}
\usepackage{tikz-cd}
\usepackage{caption}
\usepackage{subcaption}
\usepackage{listings}
\usepackage{gensymb}
\usepackage{textcomp} 
\usepackage[inkscapelatex=false]{svg}

\providecommand{\doi}[1]{\href{https://doi.org/#1}{doi:#1}}


%% file: assets/math_commands.tex
\usepackage{amsmath,amsfonts,bm}

\def\eqref#1{equation~\ref{#1}}

\def\1{\bm{1}}

\DeclareMathAlphabet{\mathsfit}{\encodingdefault}{\sfdefault}{m}{sl}
\SetMathAlphabet{\mathsfit}{bold}{\encodingdefault}{\sfdefault}{bx}{n}

\newcommand{\KL}{D_{\mathrm{KL}}}



%% file: arxiv/supplemental_arxiv.tex
{\raggedright
{\huge\sffamily\bfseries Supplementary Information\par}
\medskip
{\Large\sffamily Learning Quantum Circuit Structure for Born Machines with a Generative Transformer\par}
\medskip
{\normalsize Yuma Nakamura, Jen-Yu Chang, Mohammad Ghazi Vakili, Kerem Berk Bozkurt, Nan Yow Chen, Austin H. Cheng, Qi Gao, Ikko Hamamura, Carlos Jimenez Zepeda, Shu Kanno, Hideaki Kawaguchi, Kimberlee Keithley, Takao Kobayashi, En-Jui Kuo, Tai-Yue Li, Shunya Minami, Yoshihiro Ogura, Manav Ramprasad, Michihiko Sugawara, Yohichi Suzuki, Shumpei Uno, Varinia Bernales, and Al\'an Aspuru-Guzik\par}
}
\bigskip

\noindent This Supplementary Information has two parts. Part~I
(Sections~\ref{sec:supp_bimodal20}--\ref{sec:ablations}) contains results
that support the main text: the continuous targets at $n{=}10$ and $15$, the
structured discrete targets, a check of the training budget and protocol of
the V-QCBM+KL baseline, and control and ablation experiments. Part~II
(Sections~\ref{sec:vocab}--\ref{sec:complexity}) gives implementation details
and the settings needed to reproduce each experiment. The table below lists
where each main-text statement is supported.
\par\medskip
\begin{center}
\small
\begin{tabular}{p{0.74\linewidth}l}
\toprule
Main-text statement & SI \\
\midrule
G-QCBM+KL vs.\ V-QCBM on the continuous targets at $n{=}10$ and $15$ (distributions, CX counts) & Sec.~\ref{sec:supp_bimodal20} \\
Results on the GHZ, Dicke and Bars-and-Stripes targets, and the symmetry-aware configurations & Sec.~\ref{sec:supp_discrete} \\
Effect of the training budget and protocol on V-QCBM+KL & Sec.~\ref{sec:abl_budget} \\
The trained policy outperforms random circuits from the same vocabulary & Sec.~\ref{sec:abl_random} \\
Operator budget $G$ and multi-cycle training at $n{=}20$ & Sec.~\ref{sec:abl_ngates} \\
Choice of the per-step sample budget $N$ and the entropy coefficient $\beta$ & Secs.~\ref{sec:res_nsamples}, \ref{sec:abl_beta} \\
Policy entropy during training (qualitative observation) & Sec.~\ref{sec:abl_entropy} \\
Per-experiment settings & Tables~\ref{tab:hyperparams}, \ref{tab:per_experiment} \\
\bottomrule
\end{tabular}
\end{center}

\tableofcontents
\bigskip
\part*{Part I.\ Results supporting the main text}
\addcontentsline{toc}{part}{Part I.\ Results supporting the main text}
\noindent CX counts and circuit depths in Part~I follow the analytic counting
rule of Sec.~\ref{sec:compiled_depth}, the symmetric SUM operator pools are
defined in Sec.~\ref{sec:supp_discrete}, and per-experiment settings are
listed in Tables~\ref{tab:hyperparams} and~\ref{tab:per_experiment}.

\section{Continuous targets at $n{=}10$ and $15$}\label{sec:supp_bimodal20}

\begin{figure}[H]
\centering
\includegraphics[width=\textwidth]{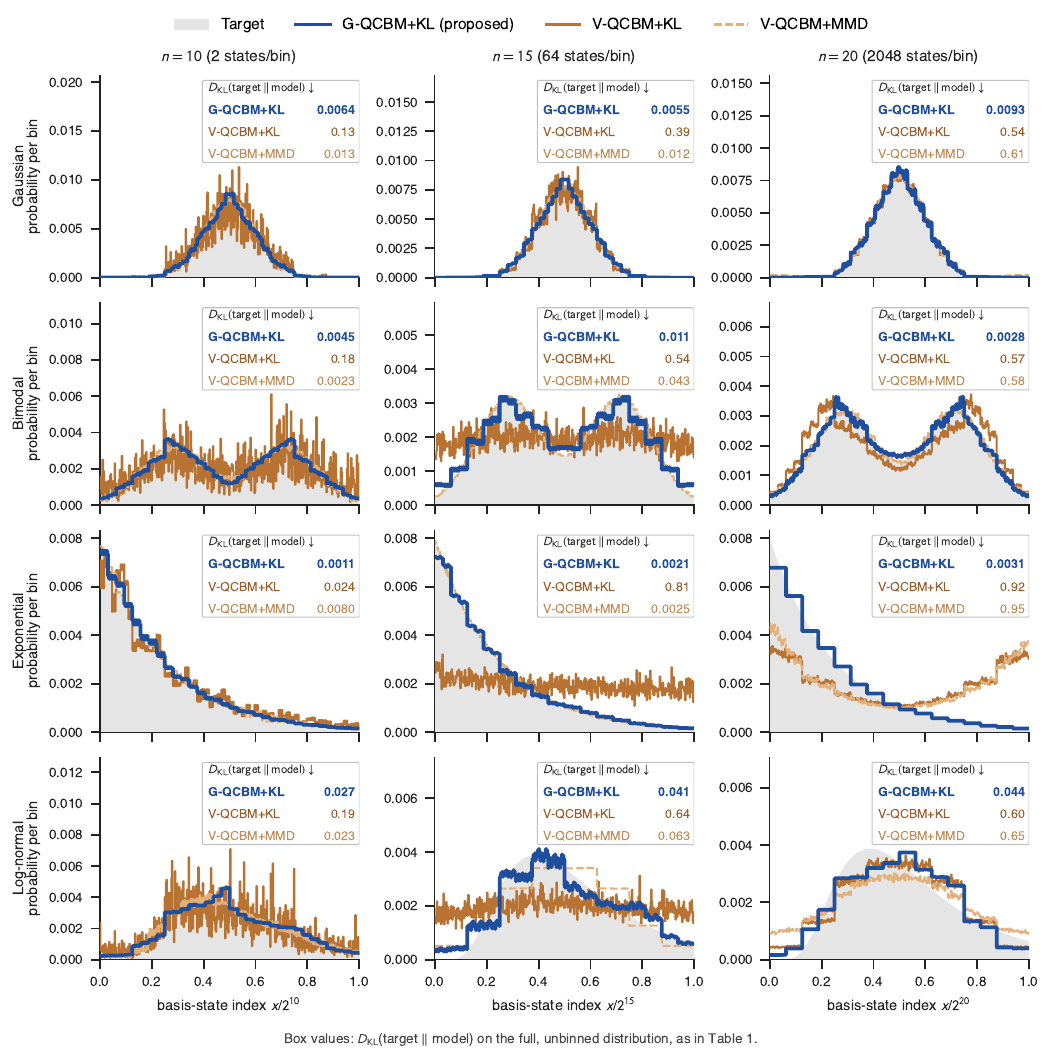}
\caption{\textbf{Target and learned distributions for the four continuous targets at $n{=}10$, $15$ and $20$.} Rows: Gaussian, bimodal, exponential, log-normal. Columns: $n{=}10$, $15$ and $20$, summed into 512 bins of $2$, $64$ and $2{,}048$ basis states for display. Light-grey fill: target; dark blue (thick): G-QCBM+KL; dark orange: V-QCBM+KL; light orange (dashed): V-QCBM+MMD. The box in each panel gives the $\KL$ on the full, unbinned distribution (Table~\ref{tab:continuous}). The $n{=}20$ column repeats Fig.~\ref{fig:bimodal20_3way}.}
\label{fig:supp_exp10_bars}
\end{figure}

\begin{figure}[H]
\centering
\includegraphics[width=0.92\textwidth]{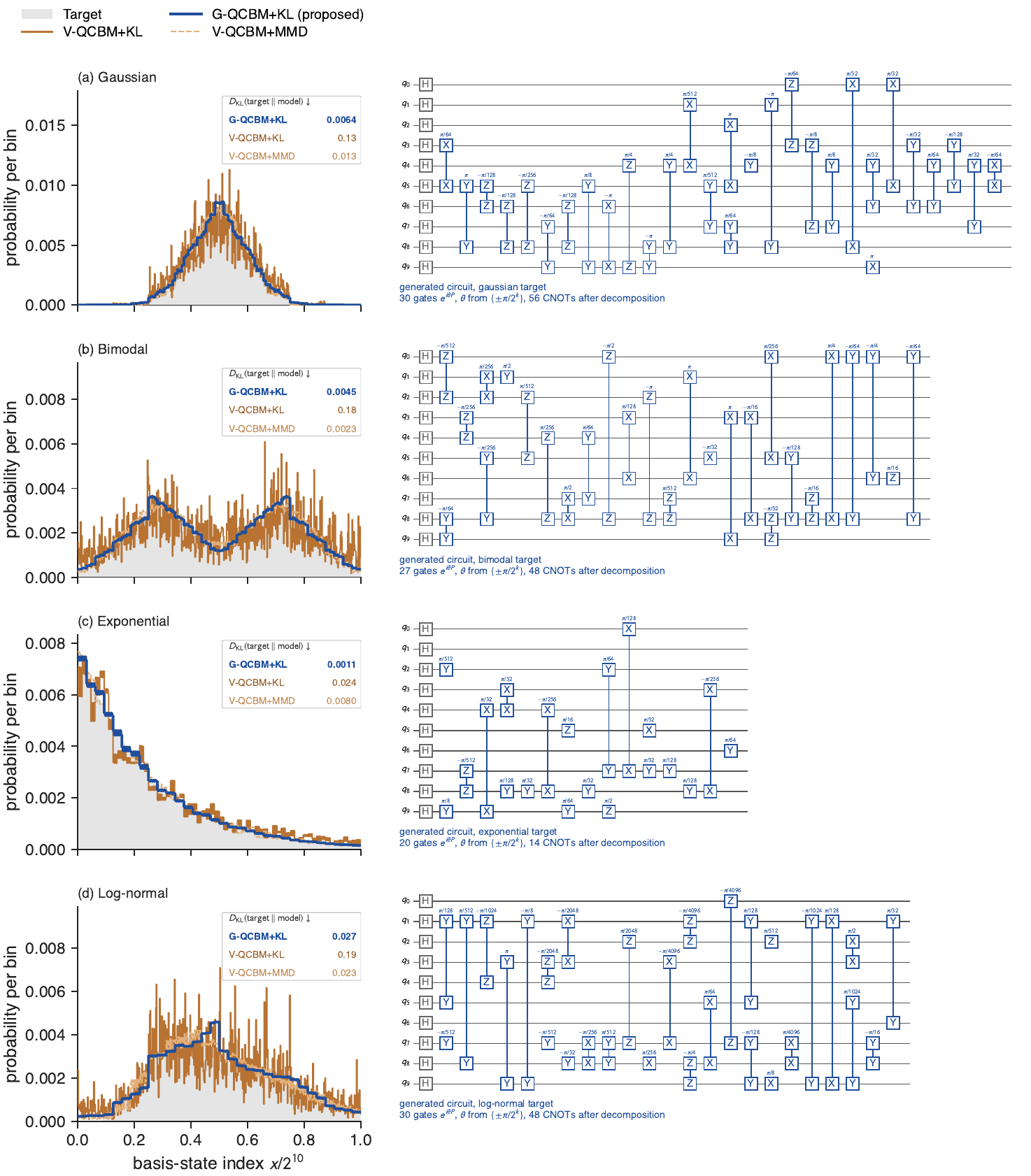}
\caption{\textbf{Distributions and G-QCBM circuits for the four continuous targets at $n{=}10$.} Rows: (a) Gaussian, (b) bimodal, (c) exponential, (d) log-normal. Left: target (light-grey fill) and learned distributions of G-QCBM+KL (dark blue, thick), V-QCBM+KL (dark orange) and V-QCBM+MMD (light orange, dashed), summed into 512 bins of 2 states; the box gives the $\KL$ on the full distribution (Table~\ref{tab:continuous}). Right: the G-QCBM+KL circuit behind each blue curve, i.e.\ the lowest-$\KL$ circuit found during training: a Hadamard layer followed by $30$, $27$, $20$ and $30$ gates $e^{i\theta P}$ with $\theta\in\{\pm\pi/2^{k}\}$ ($56$, $48$, $14$ and $48$ CNOTs after decomposition), drawn at the same gate size. Circuit (c) is the one in Fig.~\ref{fig:circuits}, which also shows the V-QCBM ansatz.}
\label{fig:supp_n10_circuits}
\end{figure}

Fig.~\ref{fig:supp_exp10_bars} extends Fig.~\ref{fig:bimodal20_3way}, which shows the four continuous targets at $n{=}20$, to $n{=}10$ and $15$; its $n{=}20$ column repeats Fig.~\ref{fig:bimodal20_3way} for comparison. Fig.~\ref{fig:supp_n10_circuits} shows all four continuous targets at $n{=}10$, together with the G-QCBM circuit behind each G-QCBM+KL result.

\begin{figure}[H]
\centering
\includegraphics[width=0.92\textwidth]{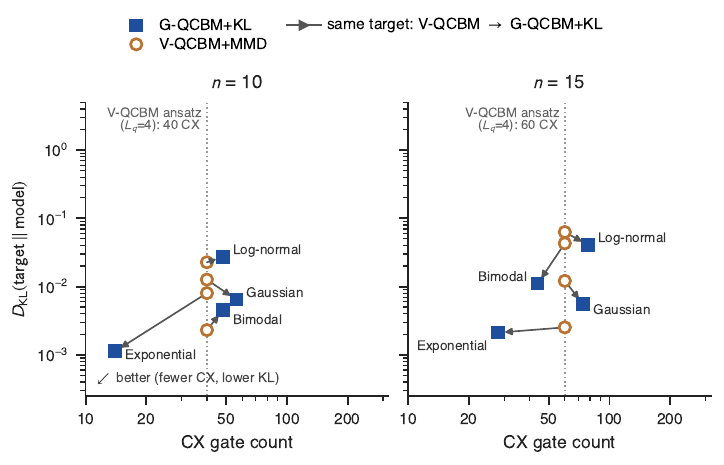}
\caption{\textbf{At $n{=}10$ and $15$, G-QCBM+KL and V-QCBM use similar CX counts.}
As Fig.~\ref{fig:cx_vs_kl}, for $n{=}10$ and $15$. Each arrow joins V-QCBM+MMD, the
stronger baseline in every cell here, to G-QCBM+KL on the same target; dotted lines
mark the $4$-layer V-QCBM ansatz ($40$ and $60$ CX). V-QCBM+MMD has the lower $\KL$
on the bimodal ($0.0023$ vs $0.0045$) and log-normal ($0.0227$ vs $0.0271$) targets at
$n{=}10$. G-QCBM+KL uses more CX than V-QCBM in five cells: Gaussian, bimodal and
log-normal at $n{=}10$, and Gaussian and log-normal at $n{=}15$.}
\label{fig:supp_cx_pairs_n10_n15}
\end{figure}

Fig.~\ref{fig:supp_cx_pairs_n10_n15} repeats the CX-versus-$\KL$ comparison of
Fig.~\ref{fig:cx_vs_kl} at $n{=}10$ and $15$.

\subsection{Step-shaped G-QCBM+KL curves at $n{=}20$}\label{sec:supp_steps}

\begin{figure}[H]
\centering
\includegraphics[width=\textwidth,height=0.8\textheight,keepaspectratio]{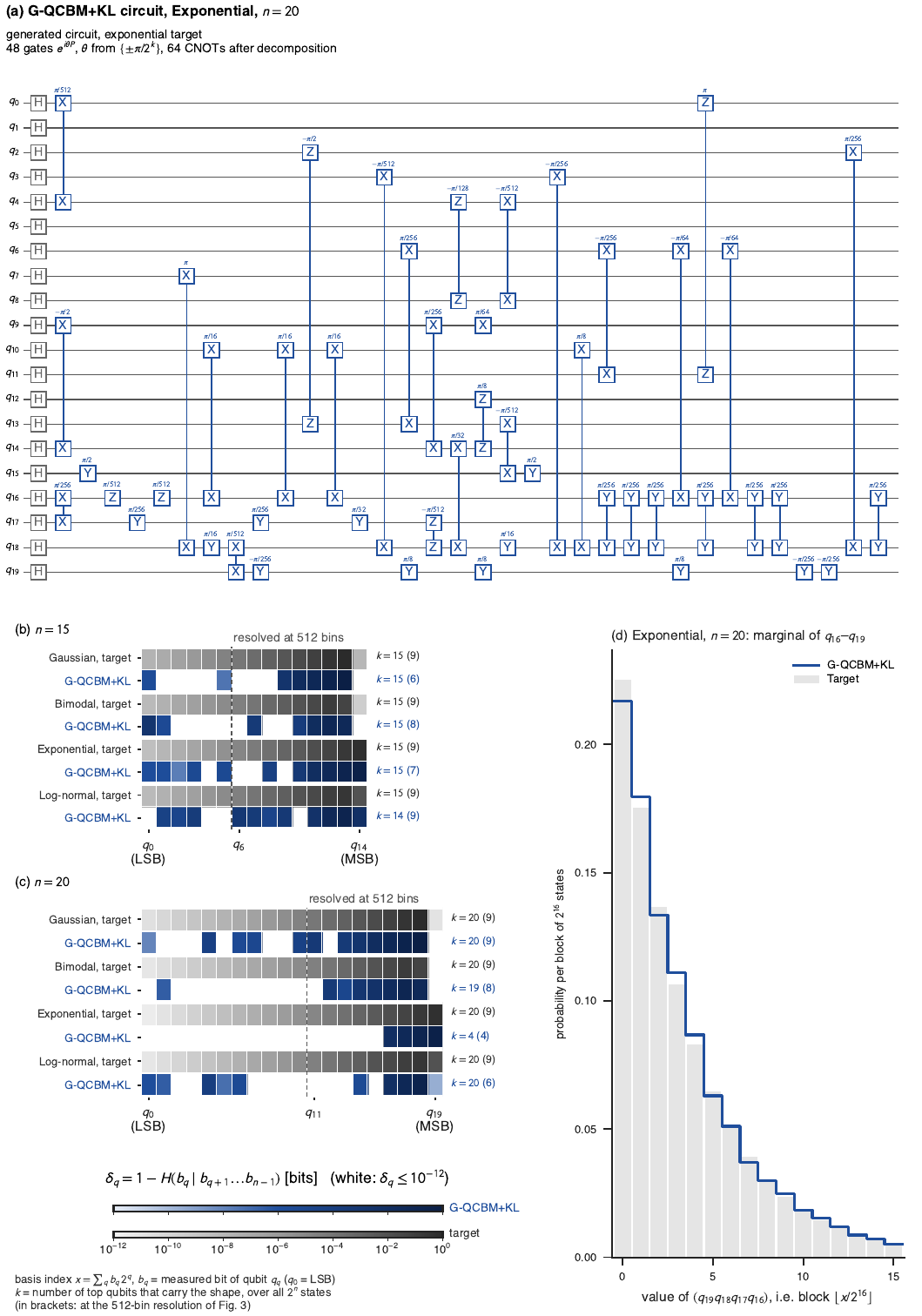}
\caption{\textbf{Only the four most significant qubits carry the shape of the 20-qubit exponential G-QCBM+KL distribution.} (a) G-QCBM+KL circuit for the exponential target at $n{=}20$ ($48$ gates, $64$ CX after decomposition). (b, c) Departure from uniform of each qubit, $\delta_q = 1 - H(b_q \mid b_{q+1},\dots,b_{n-1})$ in bits, where $b_q$ is bit $q$ of the basis-state index ($q_0$ least significant) and the lower bits are marginalised, for the target (grey) and G-QCBM+KL (blue) at $n{=}15$ (b) and $n{=}20$ (c). White: $\delta_q \le 10^{-12}$. Dashed line: lowest qubit resolved by the 512 display bins of Fig.~\ref{fig:bimodal20_3way} and Supplementary Fig.~\ref{fig:supp_exp10_bars}. $k$: number of most significant qubits that carry the shape, counted over all basis states and, in parentheses, at 512 bins. (d) Exponential target at $n{=}20$: probability of each block of $2^{16}$ basis states, i.e.\ the marginal of $q_{16}$--$q_{19}$, for the target and G-QCBM+KL.}
\label{fig:supp_qubit_shape}
\end{figure}

The G-QCBM+KL curves for the exponential and log-normal targets in Fig.~\ref{fig:bimodal20_3way}c,d look like staircases. Fig.~\ref{fig:supp_qubit_shape} shows where this comes from. We measure how far each qubit departs from uniform by $\delta_q$ (defined in the caption). These values add up to the departure of the whole distribution from uniform, $\sum_q \delta_q = n - H(p)$ in bits, and a distribution is constant over blocks of $2^m$ consecutive basis states exactly when $\delta_0 = \dots = \delta_{m-1} = 0$.

For the exponential target at $n{=}20$, $\delta_q \le 2\times 10^{-14}$\,bits on $q_0$--$q_{15}$, so the learned distribution is uniform within each block of $2^{16}$ states and the whole profile is carried by $q_{16}$--$q_{19}$ (Fig.~\ref{fig:supp_qubit_shape}c). Its 16 block probabilities follow the target to within $0.01$ (Fig.~\ref{fig:supp_qubit_shape}d). The low qubits are not left untouched. The circuit applies 25 gates to $q_0$--$q_{15}$ (Fig.~\ref{fig:supp_qubit_shape}a), but their net effect on the measured distribution is below $10^{-6}$ relative to each block. The target itself is not uniform within a block, since its $\delta_q$ falls by about a factor of four per qubit towards $q_0$. The steps are therefore an approximation, in which the factor $e^{-1/4}\approx 0.78$ by which the exponential falls across one block is replaced by a constant. Evaluated without the floor $\varepsilon$ of Eq.~\eqref{eq:kl}, the $\KL$ of this model is $0.0032$ (Table~\ref{tab:continuous} reports $0.0031$ with the floor). Of this, $0.0026$ ($81\%$) is the cost of the steps, i.e.\ of replacing the target by its average within each block, and $0.0006$ comes from the mismatch of the 16 block probabilities.

The other cells are not exactly block-uniform. For the log-normal target at $n{=}20$, the learned distribution is flat at the resolution of Fig.~\ref{fig:bimodal20_3way} below $q_{14}$, but small structure remains on lower qubits ($\delta_q$ up to $9\times 10^{-5}$\,bits), which the 512 display bins sum away. At $n{=}15$, where each display bin holds 64 states, the corresponding steps are too narrow to see. Across all cells, G-QCBM+KL reproduces the target's largest $\delta_q$ on the top few qubits and sets many of the target's small low-qubit values to zero, so it learns a coarse-grained version of the target.

\section{Structured discrete distributions}\label{sec:supp_discrete}

The full discrete-target comparison (Table~\ref{tab:discrete}) and its discussion
appear in the main text, Sec.~\ref{sec:res_disc_summary}. We evaluate
three target families, GHZ, Dicke and Bars-and-Stripes (BAS), each at
two sizes: GHZ-5 and $2{\times}2$ BAS are easy reference points; GHZ-10, the Dicke states $D^{5}_{2}$ and
$D^{10}_{5}$ (cardinality-constrained over $\binom{n}{k}$ basis
states), and $3{\times}3$ BAS are previously stuck cases for which
default $1{+}2$-body KL training stalls at
$\KL\gtrsim 0.85$. For these stuck targets G-QCBM alone receives a
\emph{target-symmetry-aware} configuration, shared by G-QCBM+KL and G-QCBM+MMD: the
Hamming-distance MMD kernel for GHZ-10 (matching the $Z_2$ bit-flip
symmetry); a permutation-symmetric SUM operator pool
$\{S_X,S_Y,S_Z,S_{XX},S_{YY},S_{ZZ},S_{XY},S_{XZ},S_{YZ}\}$ with
$S_\alpha=\sum_i\sigma_\alpha^{(i)}$ and
$S_{\alpha\beta}=\sum_{i<j}\sigma_\alpha^{(i)}\sigma_\beta^{(j)}$ for
the Dicke targets (matching the $S_n$ symmetry); and a row/column-
symmetric SUM pool augmented with diagonal off-axis $2$-body sums
for $3{\times}3$ BAS (matching the $S_R\times S_C$ symmetry). On GHZ-10 the Hamming kernel changes only the MMD
loss; the G-QCBM+KL retraining attempts on this target did not train
(every step was skipped as non-finite), so the G-QCBM+KL cell of
Table~\ref{tab:discrete} is empty. BAS $3{\times}3$
additionally uses entropy coefficient $\beta{=}0.10$. V-QCBM uses the
default layered ansatz ($L_q{=}4$ for $n{\le}5$, $L_q{=}6$ otherwise)
and the index-distance MMD kernel (bandwidths $\{0.25,0.5,1.0\}$) on
every row, with no target-specific information. G-QCBM+MMD uses the
default adaptive temperature (Eq.~\eqref{eq:adaptive_T}) on
$D^{5}_{2}$, $D^{10}_{5}$ and BAS $3{\times}3$ and the rescaled rule
of Methods~\ref{sec:methods} on the other rows. All $\KL$ values are
recomputed from each run's saved best circuit; for MMD-trained runs
this is the circuit with the lowest MMD. Below
we give per-target distribution overlays for four representative
cases and the discrete CX-versus-$\KL$ Pareto plot.

\subsection{GHZ-10 (Hamming-MMD kernel)}
\begin{figure}[H]
\centering
\includegraphics[width=0.92\textwidth]{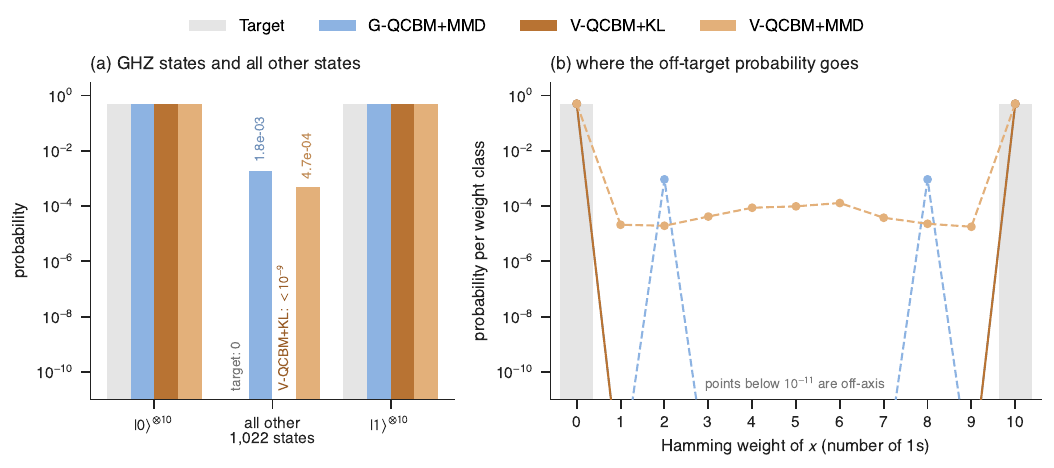}
\caption{\textbf{GHZ-10: all three models put almost all probability on the two GHZ basis states.}
(a) Probability on $\ket{0}^{\otimes 10}$, on $\ket{1}^{\otimes 10}$, and summed over the other $1{,}022$ basis states (log scale).
(b) Probability summed over the basis states of each Hamming weight (log scale); values below $10^{-11}$ fall outside the axis.
Light grey: target; light blue: G-QCBM+MMD with the Hamming-distance kernel; dark orange: V-QCBM+KL; light orange: V-QCBM+MMD.
The off-target probability is $1.8\times10^{-3}$ for G-QCBM+MMD, $4.7\times10^{-4}$ for V-QCBM+MMD and below $10^{-9}$ for V-QCBM+KL.
G-QCBM+MMD's off-target probability lies entirely in Hamming weights 2 and 8, whereas V-QCBM+MMD's is spread over weights 1--9.
G-QCBM+KL has no GHZ-10 result (Table~\ref{tab:discrete}).}
\label{fig:supp_dist_ghz10_10q}
\end{figure}

The target is the computational-basis distribution of the 10-qubit GHZ state
$(\ket{0000000000}+\ket{1111111111})/\sqrt{2}$: two valid basis states separated by Hamming distance $10$.
Switching the G-QCBM kernel from the default index-distance RBF to a
Hamming-distance RBF reflects this $Z_2$ symmetry directly in the
loss and brings G-QCBM+MMD to $\KL{=}0.0018$. Both V-QCBM baselines also solve the
target (Fig.~\ref{fig:supp_dist_ghz10_10q}): V-QCBM+MMD reaches
$\KL{=}5\times 10^{-4}$ before its step target ($\ddagger$ in Table~\ref{tab:discrete}) and V-QCBM+KL reaches $\KL{\approx}0$,
both at $60$ CX against G-QCBM+MMD's $52$. V-QCBM+MMD reaches this with the default index-distance kernel, so
the Hamming kernel is needed by G-QCBM but not by V-QCBM on this target.

\subsection{Dicke $D^{10}_{5}$ (symmetric-SUM pool)}
\begin{figure}[H]
\centering
\includegraphics[width=0.92\textwidth]{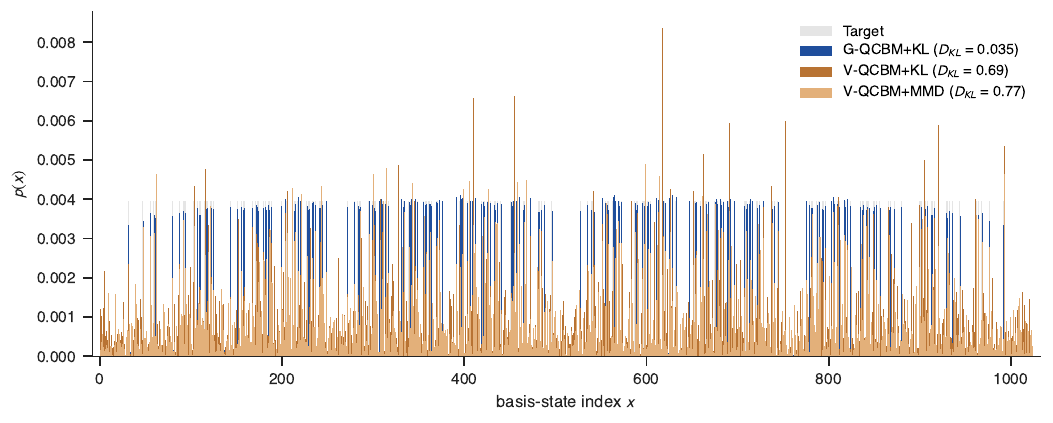}
\caption{\textbf{Dicke $D^{10}_{5}$: probability of every basis state.}
Bars give the probability of each of the $2^{10}{=}1{,}024$ basis states; the target puts $1/252\approx 0.004$ on each of the $252$ weight-5 states and zero elsewhere.
Light grey: target; dark blue: G-QCBM+KL; dark orange: V-QCBM+KL; light orange: V-QCBM+MMD.
G-QCBM+KL, with the permutation-symmetric pool, keeps its bars close to the target height on the valid states, whereas both V-QCBM baselines place probability on invalid states and spread it unevenly over the valid ones (Fig.~\ref{fig:supp_dist_cardinality_10q_weights}).}
\label{fig:supp_dist_cardinality_10q}
\end{figure}

\begin{figure}[H]
\centering
\includegraphics[width=0.92\textwidth]{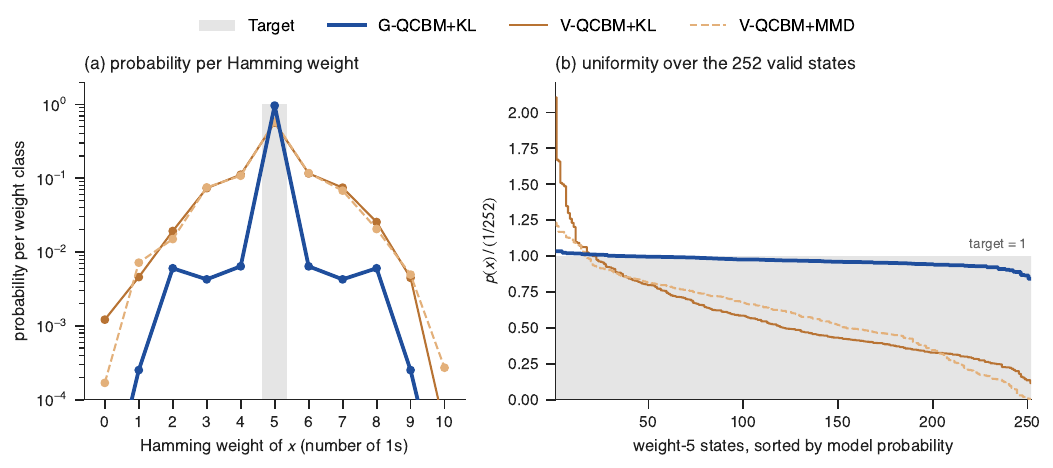}
\caption{\textbf{Dicke $D^{10}_{5}$: G-QCBM+KL keeps its probability on the weight-5 states and spreads it almost evenly across them.}
(a) Probability summed over the basis states of each Hamming weight (log scale); the target puts all probability on weight 5.
(b) The 252 weight-5 states sorted by model probability, shown as $p(x)$ relative to the target value $1/252$.
Dark blue: G-QCBM+KL; dark orange: V-QCBM+KL; light orange (dashed): V-QCBM+MMD.
G-QCBM+KL places $0.966$ of its probability on weight 5, against $0.569$ for V-QCBM+KL and $0.583$ for V-QCBM+MMD, which spread the rest over weights 2--8.
Within weight 5, G-QCBM+KL stays at $0.84$--$1.03$ times the target value, whereas V-QCBM+KL ranges over $0.12$--$2.1$ and V-QCBM+MMD over $0$--$1.23$.
G-QCBM+MMD is not shown.}
\label{fig:supp_dist_cardinality_10q_weights}
\end{figure}

The target is the computational-basis distribution of the Dicke state $D^{10}_5$: uniform over the
$\binom{10}{5}=252$ ten-bit strings with five 1s, such as $\ket{1101110000}$ and
$\ket{1100111000}$, with full $S_{10}$ permutation symmetry. Replacing the G-QCBM
operator pool with the $9$-operator permutation-symmetric SUM basis
ensures that the autoregressive trajectory stays inside the
symmetric subspace by construction. This is the only stuck target on
which G-QCBM remains strictly the best: $\KL{=}0.035$, versus
$\KL\in[0.69, 0.77]$ across both V-QCBM variants
(Fig.~\ref{fig:supp_dist_cardinality_10q}). The price is
significant: each two-body symmetric-sum token expands into
$\binom{10}{2}=45$ commuting Pauli rotations, giving $1{,}620$ CX
gates total against the $60$ CX gates of the V-QCBM ansatz---a
$27\times$ overhead exchanged for the only known solution of
$D^{10}_5$ in our benchmark. Fig.~\ref{fig:supp_dist_cardinality_10q_weights} shows how each model distributes its probability across Hamming weights and within the weight-5 states.

\subsection{Bars-and-Stripes $2{\times}2$ (4 qubits)}
\begin{figure}[H]
\centering
\includegraphics[width=0.92\textwidth]{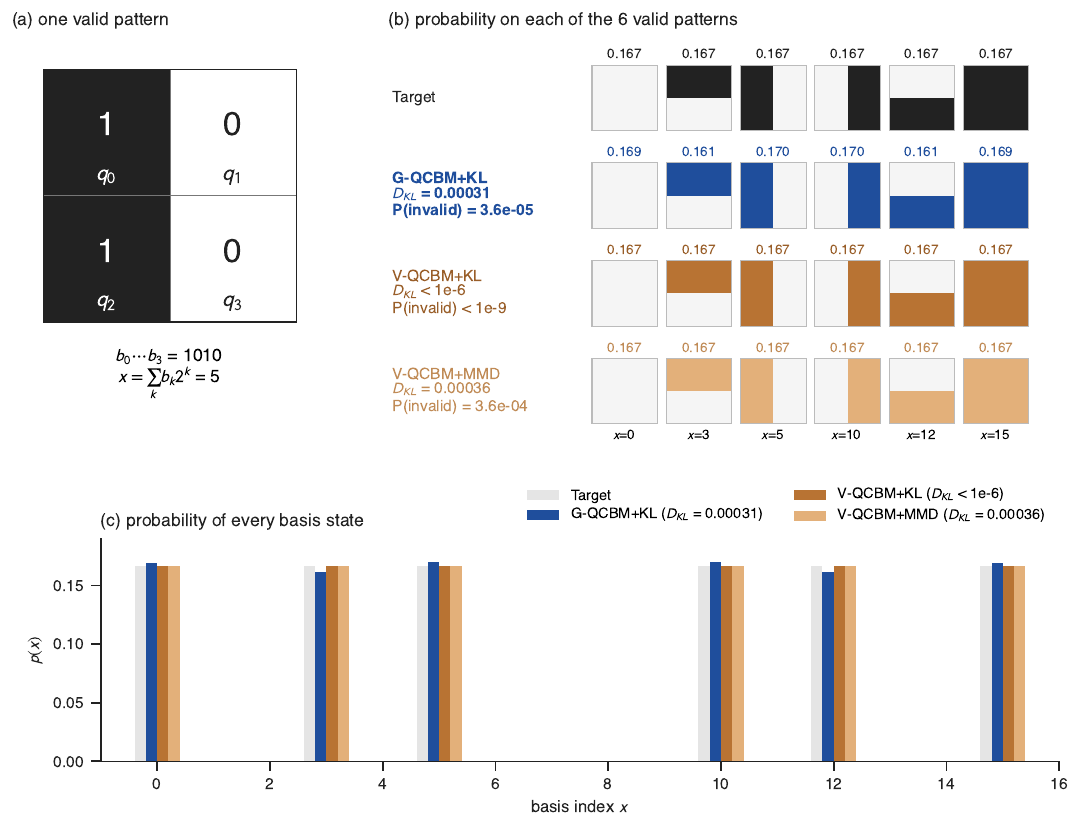}
\caption{\textbf{BAS $2{\times}2$: G-QCBM+KL and both V-QCBM baselines reproduce the six valid patterns.}
(a) Encoding of one valid pattern ($x{=}5$): pixel $(r,c)$ is qubit $q_{2r+c}$, dark pixels are 1, and $x=\sum_k b_k 2^k$.
(b) Probability of each valid pattern ($x = 0, 3, 5, 10, 12, 15$), printed above it, for the target and each model; row labels give $\KL$ and the total probability on invalid states, $P(\mathrm{invalid})$.
(c) Probability of all $16$ basis states.
Target: black in (b), light grey in (c); dark blue: G-QCBM+KL; dark orange: V-QCBM+KL; light orange: V-QCBM+MMD.
All three models put $0.161$--$0.170$ on each valid pattern (target $1/6$); $P(\mathrm{invalid})$ is $3.6\times10^{-5}$ for G-QCBM+KL, below $10^{-9}$ for V-QCBM+KL and $3.6\times10^{-4}$ for V-QCBM+MMD.
G-QCBM+MMD is not shown.}
\label{fig:supp_dist_bas4_4q}
\end{figure}

The smallest BAS instance, with $6$ valid patterns. G-QCBM+KL and both V-QCBM baselines
solve it nearly perfectly (Fig.~\ref{fig:supp_dist_bas4_4q}): G-QCBM+KL
reaches $\KL{=}3\!\times\!10^{-4}$ in $26$ CX, V-QCBM+MMD
reaches $\KL{=}4\!\times\!10^{-4}$ in $16$ CX, and V-QCBM+KL
reaches $\KL{\approx}0$ in $16$ CX. At this scale,
KL training with the default $1{+}2$-body pool already
suffices.

\subsection{Bars-and-Stripes $3{\times}3$ (9 qubits)}
\begin{figure}[H]
\centering
\includegraphics[width=0.92\textwidth]{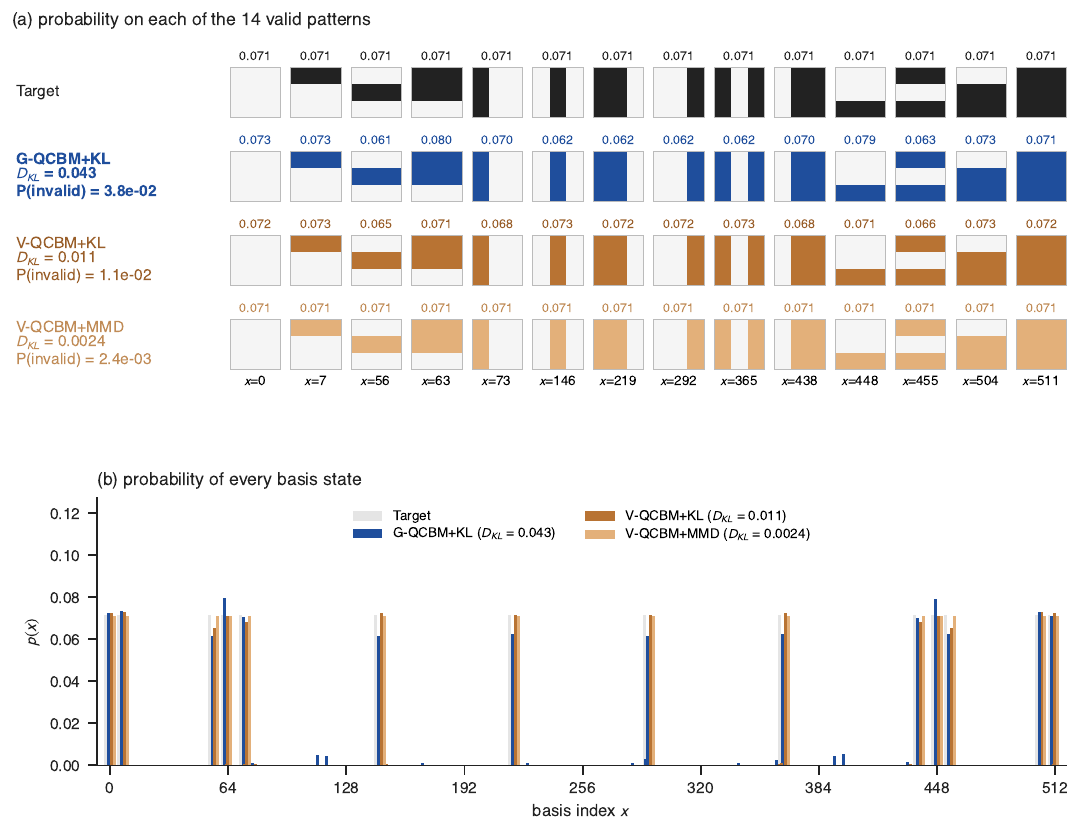}
\caption{\textbf{BAS $3{\times}3$: both V-QCBM baselines reproduce the $14$ valid patterns more evenly than G-QCBM+KL and leak less probability to invalid states.}
(a) Probability of each valid pattern ($x = 0, 7, 56, 63, 73, 146, 219, 292, 365, 438, 448, 455, 504, 511$), drawn as $3{\times}3$ images with the probability printed above, for the target and each model; row labels give $\KL$ and $P(\mathrm{invalid})$.
(b) Probability of all $512$ basis states.
Colours as in Fig.~\ref{fig:supp_dist_bas4_4q}.
The target puts $1/14\approx 0.071$ on each pattern.
G-QCBM+KL, with the row/column-symmetric pool, ranges over $0.061$--$0.080$ per pattern and leaks $P(\mathrm{invalid}){=}0.038$, visible in (b) as small bars at invalid indices.
V-QCBM+KL ranges over $0.065$--$0.073$ with $P(\mathrm{invalid}){=}0.011$, spread too thinly to be visible in (b), and V-QCBM+MMD gives $0.071$ on every pattern with $P(\mathrm{invalid}){=}0.0024$.
G-QCBM+MMD is not shown.}
\label{fig:supp_dist_bas9_9q}
\end{figure}

The $3{\times}3$ BAS distribution has $14$ valid patterns and a row
$\times$ column symmetry group $S_3\times S_3$. A row/column-
symmetric SUM pool augmented with diagonal off-axis $2$-body sums
(78 operators total) brings G-QCBM down to $\KL{=}0.043$ at $270$ CX
gates. However, both V-QCBM baselines reach a lower $\KL$ in only
$54$ CX gates: $0.0024$ for V-QCBM+MMD (not converged, $\ddagger$;
Fig.~\ref{fig:supp_dist_bas9_9q}) and $0.0115$ for V-QCBM+KL
(Table~\ref{tab:discrete}). This reverses the $D^{10}_{5}$ result: on
BAS-$3{\times}3$ the continuous-parameter ansatz, not the target-
symmetry-aware pool, is the more efficient path.

\subsection{Discrete CX-vs-$\KL$ Pareto plot}\label{sec:supp_cx_discrete}

\begin{figure}[H]
\centering
\includegraphics[width=0.78\textwidth]{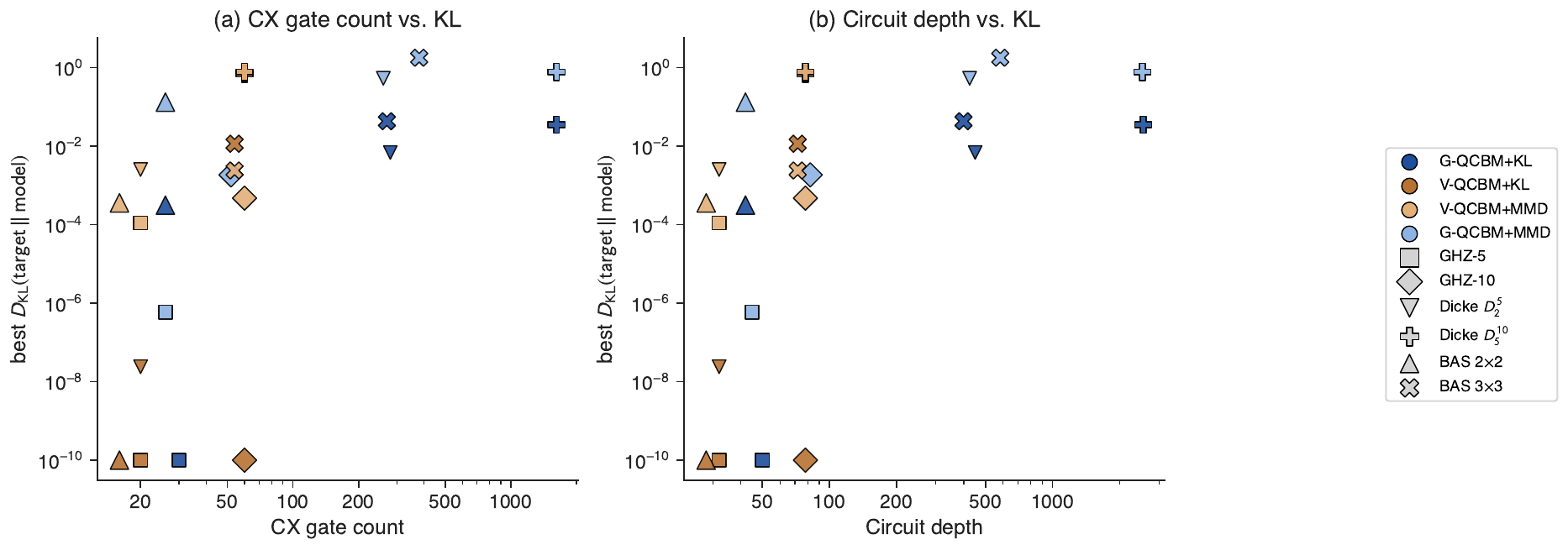}
\caption{\textbf{CX-gate count (a) and circuit depth (b) versus converged $\KL$ for the discrete targets of Table~\ref{tab:discrete}.}
Colour encodes method (G-QCBM+KL dark blue, G-QCBM+MMD light blue, V-QCBM+KL dark orange,
V-QCBM+MMD light orange) and marker shape the target. CX and depth are analytic counts
(Sec.~\ref{sec:compiled_depth}). Values with $\KL\approx 0$ are drawn at $10^{-10}$. GHZ-10
has a single G-QCBM run (Hamming-MMD kernel), shown as G-QCBM+MMD. On $D^{10}_{5}$ G-QCBM+KL
reaches about $20\times$ lower $\KL$ than either V-QCBM baseline but uses $1620$ CX against
$60$; on BAS-$3{\times}3$ V-QCBM+MMD reaches a lower $\KL$ than G-QCBM+KL at a lower CX cost
($54$ vs.\ $270$), and on GHZ-$10$ a lower $\KL$ than G-QCBM+MMD at a slightly higher CX cost
($60$ vs.\ $52$).}
\label{fig:supp_cx_discrete}
\end{figure}

\section{Adequacy of the V-QCBM+KL baseline: training budget and protocol}\label{sec:abl_budget}

To test whether the V-QCBM+KL results depend on the training budget,
we train V-QCBM+KL with the exact $\KL$ gradient on the single-mode
Gaussian at $n\in\{5,10,15\}$ ($L_q{=}4$, $6$ and $8$) with Adam at two
constant learning rates, $0.01$ and $0.03$, for $3{,}000$, $1{,}000$ and
$500$ steps without early stopping. All runs at a given $n$ start from
the same uniform random initialisation (seed $42$). These settings
differ from the Table~\ref{tab:continuous} protocol (lr $0.005$, up to
$4{,}000$ steps; Table~\ref{tab:per_experiment}).

\begin{figure}[H]
\centering
\includegraphics[width=\textwidth]{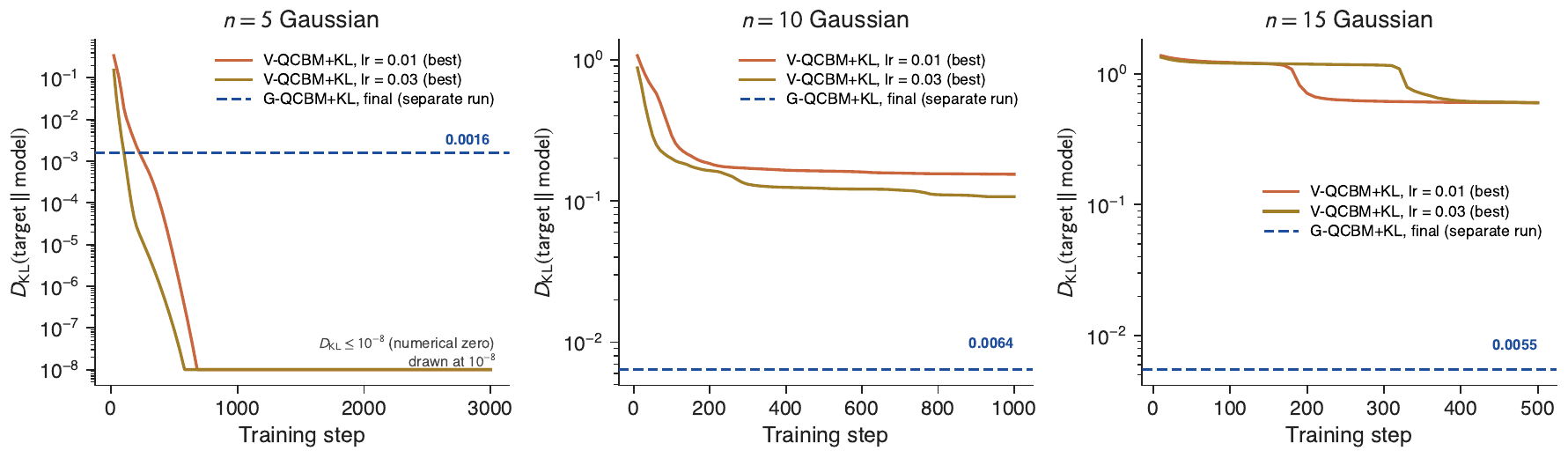}
\caption{V-QCBM+KL training trajectories on single-mode Gaussian
targets at three qubit counts and two reduced learning rates, with the exact
$\KL$ gradient. Running best $\KL$ of V-QCBM+KL at lr $0.01$ (reddish orange)
and lr $0.03$ (ochre). Dashed blue line: final $\KL$ of a separately trained G-QCBM+KL model
on the same target, shown as a reference level, not a trajectory. At $n{=}5$ both runs reach $\KL{\approx}0$ (values
below $10^{-8}$ are drawn at $10^{-8}$), below the G-QCBM+KL reference.
At $n{=}10$ and $15$ they stay above it and are still improving when
the step budget ($1{,}000$ and $500$ steps) ends.}
\label{fig:s10_budget}
\end{figure}

With the exact gradient of $\KL$ (Sec.~\ref{sec:results}), the 5-qubit runs reach $\KL{\approx}0$ at
both learning rates, below the G-QCBM reference, while the 10- and
15-qubit runs reach $\KL{=}0.107$--$0.154$ and $0.600$, respectively,
and are still improving when the step budget ends. Within these
budgets, the gap to G-QCBM at $n\geq 10$ therefore reflects the
training budget rather than a limit of the ansatz/loss combination. This 5-qubit result follows the trend seen across the continuous
targets as the qubit count grows. At $n{=}10$, V-QCBM+MMD reaches a
lower $\KL$ than G-QCBM+KL on two of the four targets (bimodal and
log-normal); at $n{=}15$, G-QCBM+KL is lower on all four, by
$1.2$--$3.9\times$ (Fig.~\ref{fig:supp_cx_pairs_n10_n15}); and at
$n{=}20$, it is lower on all four by $14$--$300\times$ (main-text
Fig.~\ref{fig:cx_vs_kl}). Within the training budgets used here and
for $n\le 20$, the advantage of G-QCBM therefore grows with system size.

\paragraph{Training protocol at $n{=}20$.}
Table~\ref{tab:continuous} reports V-QCBM+KL at $n{=}20$
with the single-trajectory protocol used at $n\le 15$ (lr $0.005$, up
to $4{,}000$ steps), whereas V-QCBM+MMD at $n{=}20$ uses multi-cycle
training (lr $0.1$, $20$-step cycles; Methods~\ref{par:multicycle}). Table~\ref{tab:n20_protocol} compares
the two protocols for V-QCBM+KL on the same $L_q{=}10$ ansatz with
the exact KL gradient. Multi-cycle training stops after $53$--$60$
parameter updates and about $40$\,min per target, whereas the
single-trajectory protocol needs about $50$\,h to reach step
$4{,}000$. The resulting $\KL$ differs by $0.4$--$9\%$, and under both
protocols V-QCBM+KL remains $14$--$310\times$ above G-QCBM+KL. This
comparison covers the KL objective only; V-QCBM+MMD was not re-run
with the single-trajectory protocol.

\begin{table}[H]
\centering
\caption{V-QCBM+KL at $n{=}20$ under the two training protocols
(exact KL gradient, $L_q{=}10$).
Multi-cycle: lr $0.1$, $20$-step cycles, early-stopping patience $12$
within a cycle, stop once a cycle improves the best $\KL$ by less than
$1\%$ (the $\ddagger$ protocol of Table~\ref{tab:continuous}).
Single-trajectory: lr $0.005$, up to $4{,}000$ steps, patience $300$,
resumed from saved parameters after job preemptions; $\KL$ is the best
value up to step $4{,}000$. Steps count parameter updates. Wall-clock
is training time summed over cycles or job attempts, excluding queue
time. $\Delta$: multi-cycle $\KL$ relative to single-trajectory $\KL$.}
\label{tab:n20_protocol}
\small\setlength{\tabcolsep}{4pt}
\begin{tabular}{lccccccc}
\toprule
 & \multicolumn{3}{c}{Multi-cycle (lr $0.1$)} & \multicolumn{2}{c}{Single-trajectory (lr $0.005$)} & & \\
\cmidrule(lr){2-4}\cmidrule(lr){5-6}
Target & $\KL$ & Steps & Wall-clock & $\KL$ & Wall-clock & $\Delta$ & G-QCBM+KL \\
\midrule
Gaussian    & $0.5861$ & $53$ & $39$\,min & $0.5367$ & $50.5$\,h & $+9.2\%$ & $0.0093$ \\
Bimodal     & $0.5752$ & $53$ & $38$\,min & $0.5727$ & $50.4$\,h & $+0.4\%$ & $0.0028$ \\
Exponential & $0.9592$ & $53$ & $40$\,min & $0.9222$ & $50.4$\,h & $+4.0\%$ & $0.0031$ \\
Log-normal  & $0.6215$ & $60$ & $41$\,min & $0.6016$ & $50.7$\,h & $+3.3\%$ & $0.0441$ \\
\bottomrule
\end{tabular}
\end{table}

\section{Controls and ablations}\label{sec:ablations}

This section reports one non-learning control, the random-circuit
baseline (Sec.~\ref{sec:abl_random}), and three sweeps of G-QCBM+KL
hyperparameters: the operator budget $G$ (Sec.~\ref{sec:abl_ngates}), the
per-step sample budget $N$ (Sec.~\ref{sec:res_nsamples}) and the entropy
coefficient $\beta$ (Sec.~\ref{sec:abl_beta}). Sec.~\ref{sec:abl_entropy}
adds a qualitative observation on the policy entropy during training.

\subsection{Random-circuit baseline}\label{sec:abl_random}

To confirm that the autoregressive policy performs meaningful
optimisation rather than benefiting from the structure of the
operator pool alone, we evaluate a non-learning control: draw $N_{\mathrm{rand}}$
circuits uniformly at random from the same joint vocabulary
$\mathcal{V}$ (identical $|\mathcal{P}|$ and $K=12$) at the same
gate count $G$, and report the best $\KL$ achieved among the $N_{\mathrm{rand}}$
random samples.

\begin{figure}[H]
\centering
\includegraphics[width=0.78\textwidth]{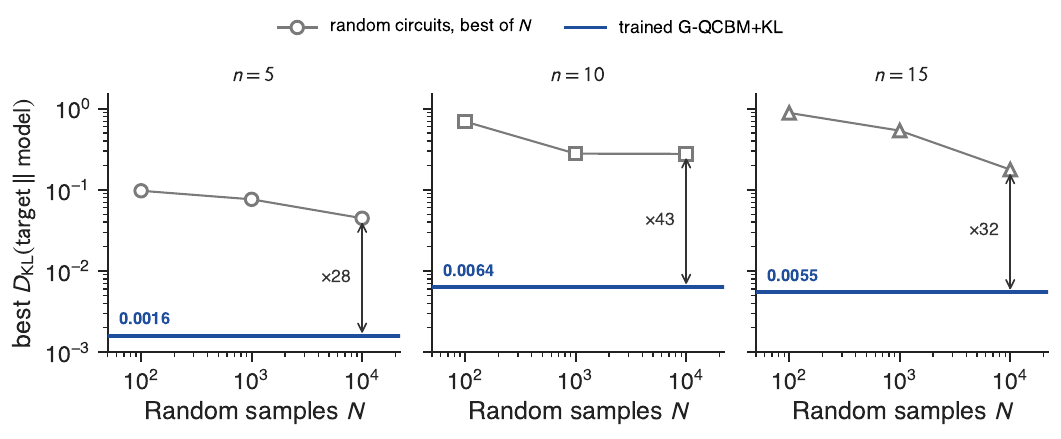}
\caption{Random-circuit baseline on the single-mode Gaussian target
at $n\in\{5,10,15\}$, one panel per qubit count. Grey open markers:
best $\KL$ among $N_{\mathrm{rand}}\in\{10^2,10^3,10^4\}$ uniformly sampled circuits.
Solid blue lines: trained G-QCBM+KL on the same target; the $n{=}5$
value is the best of five seeds. Even at $N_{\mathrm{rand}}{=}10^4$, the best random
circuit has $28$--$43\times$ higher $\KL$ than the trained model,
ruling out a ``lucky operator pool'' explanation of the main results.}
\label{fig:s10_random}
\end{figure}

\subsection{Operator-budget ($G$) ablation}\label{sec:abl_ngates}

We fix the target to the single-mode Gaussian and sweep the
per-circuit operator-token budget $G\in\{20,30,50\}$ at
$n\in\{10,15,20\}$, training G-QCBM+KL from scratch for $3{,}000$
iterations per run ($N{=}20$, $K{=}9$; single-shot).
Table~\ref{tab:abl_ngates} shows that the best $\KL$ after $3{,}000$
iterations is non-monotonic in $G$.
The best single-shot $\KL$ at $n{=}10$ is $0.019$, at $G{=}50$, but at
$n{=}20$ the best single-shot value, $0.067$, is at $G{=}30$, with
$\KL{=}0.244$ at $G{=}20$ and $0.176$ at $G{=}50$. Multi-cycle training
(Methods~\ref{par:multicycle}) at $G{=}50$ reaches $\KL{=}0.0093$ at
$n{=}20$, $19\times$ below the single-shot run at the same $G$ but after
more training iterations, so the non-monotonicity reflects training time
rather than circuit capacity. This multi-cycle run is the $n{=}20$ Gaussian entry of
Table~\ref{tab:continuous}; the $n{=}10$ and $15$ Gaussian entries there come
from separate, longer runs (Table~\ref{tab:per_experiment}) and are
therefore lower than the single-shot values here.

\begin{table}[H]
\centering
\caption{G-QCBM+KL best $\KL$ on the single-mode Gaussian
across operator budgets $G$ and qubit counts $n$. Single-shot:
$3{,}000$ iterations from cold start. Multi-cycle:
Methods~\ref{par:multicycle}.}
\label{tab:abl_ngates}
\begin{tabular}{lccc}
\toprule
Protocol & $n=10$ & $n=15$ & $n=20$ \\
\midrule
Single-shot $G{=}20$ & $0.0296$ & $0.0369$ & $0.2439$ \\
Single-shot $G{=}30$ & $0.0644$ & $0.0143$ & $0.0666$ \\
Single-shot $G{=}50$ & $0.0193$ & $0.0820$ & $0.1759$ \\
Multi-cycle $G{=}50$ & ---      & ---      & $\mathbf{0.0093}$ \\
\bottomrule
\end{tabular}
\end{table}

\subsection{Sample-size ($N$) ablation}\label{sec:res_nsamples}

\begin{figure}[h]
\centering
\includegraphics[width=0.96\textwidth]{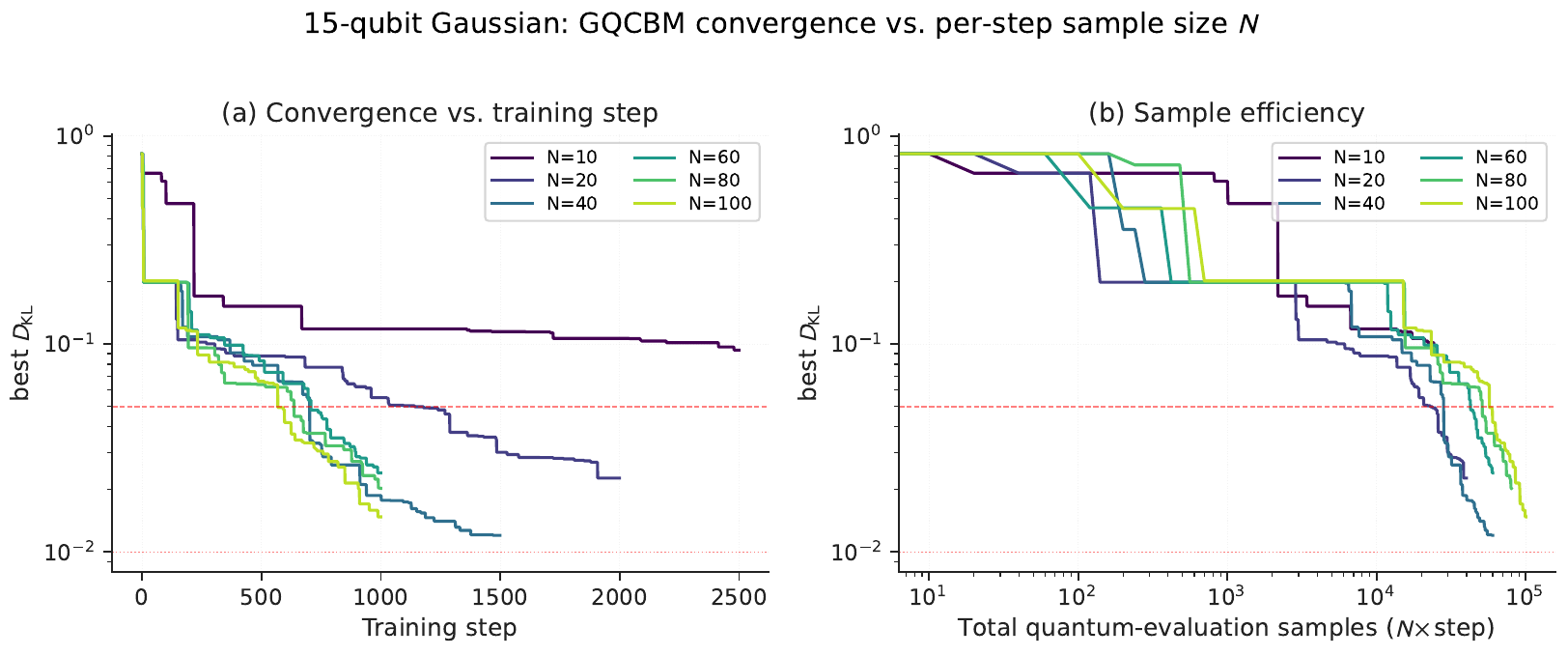}
\caption{15-qubit Gaussian G-QCBM+KL, per-step sample budget
$N\in\{10,20,40,60,80,100\}$. (a)~Best $\KL$ vs.\ training
step. (b)~Best $\KL$ vs.\ total quantum-state evaluations
($N\!\times\!\mathrm{step}$); the curves collapse to within a factor
of two at low-to-mid total-evaluation budgets, indicating that
$\KL$-per-evaluation is approximately $N$-invariant while all
trajectories are still actively improving (Sec.~\ref{sec:res_nsamples}).}
\label{fig:nsweep}
\end{figure}

We next vary the per-step sample budget $N$, the number of circuits
sampled between policy updates. Figure~\ref{fig:nsweep} sweeps
$N\in\{10,20,40,60,80,100\}$ on the 15-qubit Gaussian. Panel~(a)
plots best-$\KL$ trajectories against training step. The trajectory
with $N{=}10$ remains above $\KL{=}0.05$ after its $2{,}500$ steps ($\KL{=}0.094$).
Among the larger budgets, $N{=}40$ and $N{=}100$ reach $\KL{<}0.02$
at the same step budget, while $N{=}60$ and $N{=}80$ plateau just
above this threshold ($\KL\approx 0.020$--$0.024$), so convergence
quality is not strictly monotonic in $N$ at fixed step count. Panel~(b)
rescales the horizontal axis to total quantum-state evaluations
$N\!\times\!\mathrm{step}$. The six trajectories collapse onto a
single curve to within a factor of two at low-to-mid total-sample
budgets ($\lesssim 2\times 10^4$ evaluations); at larger budgets the
curves diverge further (up to $\sim 8\times$), because the
lower-$N$ trajectories terminate at fewer total evaluations under
early stopping and their flat tails no longer track the
still-improving higher-$N$ curves. Sample efficiency, defined as
$\KL$ per quantum-state evaluation, is therefore approximately
$N$-invariant only over the range where all six trajectories are
still actively improving.
Increasing $N$ therefore buys faster wall-clock convergence by
reducing the number of gradient steps required to reach a target
$\KL$, but it does not reduce the total quantum-resource budget.
The per-step minibatch sizes used in Table~\ref{tab:continuous} ($N{=}20$, or $30$ for two $n{=}10$ cells) are consequently a balance between
gradient-noise reduction and quantum-evaluation cost, rather than a
sample-efficiency optimum.

\subsection{Entropy regularisation sweep}\label{sec:abl_beta}

We sweep $\beta\in\{0.01, 0.02, 0.03, 0.05, 0.10, 0.15\}$ on the
5-qubit Gaussian target with all other settings fixed ($G{=}20$,
$N{=}50$, $K{=}12$, $2{,}000$ steps) and a single seed.

\begin{figure}[H]
\centering
\includegraphics[width=0.72\textwidth]{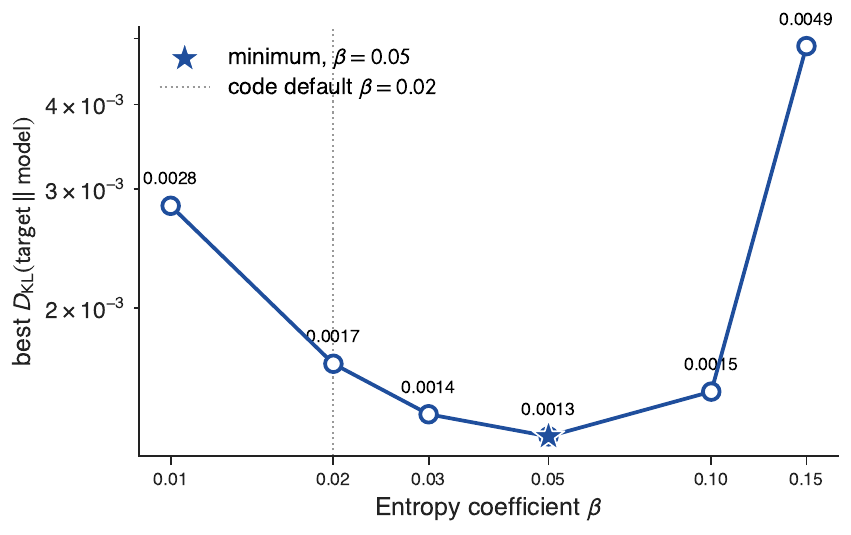}
\caption{Entropy-coefficient sweep on the 5-qubit Gaussian target.
$D_{\mathrm{KL,best}}$ is lowest at $\beta=0.05$ (star). It is
$28\%$ higher at $\beta=0.02$, the default used for most continuous-benchmark
runs, $16\%$ higher at $\beta=0.10$, and $3.8\times$ higher at
$\beta=0.15$, consistent with an exploration--exploitation trade-off.
Single seed, $2{,}000$ steps.}
\label{fig:s10_beta}
\end{figure}

\subsection{Policy-entropy collapse during training}\label{sec:abl_entropy}
Across the runs we examined, the training-time entropy of the policy
collapses sharply once the buffer has accumulated enough
low-$\KL$ circuits, and the running-best $\KL$ drops within the same
window;
we leave its quantitative characterisation to future work.
\part*{Part II.\ Implementation details and reproducibility}
\addcontentsline{toc}{part}{Part II.\ Implementation details and reproducibility}

\section{Joint (Operator, Angle) Token Vocabulary}\label{sec:vocab}

\subsection{Pauli Operator Pool}

For an $n$-qubit system, the base operator set $\mathcal{P}$ consists of all
single-qubit and two-qubit Pauli operators under all-to-all connectivity:
\begin{equation}
\mathcal{P} = \{X_i, Y_i, Z_i\}_{i=0}^{n-1} \;\cup\;
              \{X_iX_j,\, Y_iY_j,\, Z_iZ_j\}_{i<j},
\end{equation}
so that $|\mathcal{P}| = 3n + 3\binom{n}{2} = \tfrac{3}{2}n(n+1)$. As a
worked example, $n=6$ yields $18$ single-qubit operators and $45$ two-qubit
operators, $|\mathcal{P}| = 63$ in total.

\subsection{Discrete Angle Set}

The angle grid is a log-spaced symmetric set,
\begin{equation}
\mathcal{A}_K = \left\{ \pm\frac{\pi}{2^k} \;\middle|\; k = 0, 1, \ldots, K \right\}
                \cup \{0\},
\end{equation}
of cardinality $|\mathcal{A}_K| = 2(K+1) + 1 = 2K + 3$. The finest non-zero
angle is $\pm\pi/2^K$ and the coarsest is $\pm\pi$. Log spacing places
multiplicative resolution where it is needed: one-third of the alphabet
covers $|\theta|\geq\pi/8$ (coarse exploration), the remaining two-thirds
cover $|\theta|<\pi/8$ (fine tuning).

\subsection{Joint Vocabulary and Token Encoding}

The vocabulary is the Cartesian product $\mathcal{P}\times\mathcal{A}_K$
augmented by one beginning-of-sequence (BOS) symbol:
\begin{equation}
|\mathcal{V}| = |\mathcal{P}|\cdot|\mathcal{A}_K| + 1
              = \tfrac{3}{2}n(n+1)(2K+3) + 1,
\label{eq:vocab_size}
\end{equation}
where token index $0$ is reserved for BOS. Each non-BOS index
$v\in\{1,\dots,|\mathcal{V}|-1\}$ deterministically encodes one
(operator, angle) pair through the division--modulo rule
\begin{equation}
\mathrm{op\_idx}(v) = \left\lfloor (v-1)\,/\,|\mathcal{A}_K|\right\rfloor,
\qquad
\mathrm{ang\_idx}(v) = (v-1)\bmod |\mathcal{A}_K|.
\label{eq:divmod}
\end{equation}
Equation~\eqref{eq:divmod} is invertible: selecting any token simultaneously
fixes the Pauli generator $P_v\in\mathcal{P}$ and its rotation angle
$\theta_v\in\mathcal{A}_K$. The resulting circuit therefore contains no
continuous free parameters.

\section{Quantum Circuit Model}\label{sec:circuit}

\subsection{Circuit Ansatz}

For an ordered sequence of $G$ token indices $(v_1,\ldots,v_G)$ the circuit is
\begin{equation}
\ket{\psi_c} = \prod_{g=1}^{G} e^{i\theta_{v_g}P_{v_g}}\,H^{\otimes n}\ket{0}^{\otimes n}.
\end{equation}
Each rotation $e^{i\theta P}$ is implemented through the CUDA-Q
\texttt{exp\_pauli} kernel; gates whose discrete angle satisfies
$|\theta_{v_g}|<10^{-8}$ are treated as identities and skipped.

\subsection{Born Machine Distribution}

The model distribution is defined by the Born rule
\begin{equation}
p_c(x) = \left|\braket{x}{\psi_c}\right|^2,\qquad x\in\{0,1\}^n,
\end{equation}
evaluated exactly from the CUDA-Q state vector (no shot sampling). The
\texttt{nvidia} target with \texttt{option='fp64'} provides FP64-precision
state-vector simulation throughout this work.

\subsection{Circuit Depth Count: Worked Example}\label{sec:compiled_depth}

CX counts and circuit depths are counted analytically over the native gate
set $\{R_x, R_y, R_z, \mathrm{CNOT}\}$, one token at a time:
\begin{itemize}
  \item Single-qubit Pauli rotation ($X_i, Y_i, Z_i$): depth $1$, $0$ CNOTs.
  \item Two-qubit Pauli rotation ($X_iX_j, Y_iY_j, Z_iZ_j$): the standard
        \texttt{CNOT--Rz--CNOT} sandwich, depth $3$ and $2$ CNOTs. More
        generally, a weight-$w$ Pauli term costs $2(w-1)$ CNOTs and depth
        $2w-1$, and a SUM token is counted term by term.
\end{itemize}
Depths add over tokens: gates on disjoint qubits are not parallelised,
basis-change rotations and the initial Hadamard layer are not counted,
and zero-angle tokens are skipped. The reported depth is therefore a
sequential gate count, not the depth of a scheduled, transpiled circuit.

\paragraph{Worked example.}
The 10-qubit exponential circuit of Fig.~\ref{fig:circuits}b ($G=20$, no
zero-angle tokens) contains $13$ single-qubit and $7$ two-qubit Pauli
rotations, giving
\begin{align*}
\text{CNOTs} &= 13\cdot 0 + 7\cdot 2 = 14,\\
\text{depth} &= 13\cdot 1 + 7\cdot 3 = 34.
\end{align*}
Across the G-QCBM+KL circuits of Table~\ref{tab:continuous} the depth
ranges from $1.7\,G$ to $2.9\,G$, depending on the learned
1-body/2-body composition; with the default pool, $3G$ is an upper bound.
The symmetric SUM pools of Table~\ref{tab:discrete} give much deeper
circuits, because each SUM token expands into many Pauli terms.

\section{Autoregressive Circuit Generation}\label{sec:generation}

\subsection{Transformer Architecture}

The circuit generator is a GPT-style decoder-only causal transformer.
Table~\ref{tab:arch} lists the architectural components; the specific
embedding width, depth, and head count used throughout this work are
stated in the Methods section.

\begin{table}[H]
\centering
\caption{Transformer architecture specification.}
\label{tab:arch}
\begin{tabular}{ll}
\toprule
Component & Specification \\
\midrule
Vocabulary size       & $|\mathcal{V}|$ as in Eq.~\eqref{eq:vocab_size} \\
Sequence length       & $G$ gate tokens (+1 BOS) \\
Token embedding       & $|\mathcal{V}| \to d$, learned \\
Positional encoding   & Learned absolute, $G+1$ positions \\
Attention             & Causal multi-head self-attention \\
Normalisation         & Pre-norm LayerNorm (\texttt{norm\_first=True}) \\
Activation            & GELU \\
Output projection     & $d \to |\mathcal{V}|-1$ (logits over non-BOS tokens) \\
\bottomrule
\end{tabular}
\end{table}

\subsection{Autoregressive Sampling}

At generation step $t\in\{1,\ldots,G\}$ the conditional distribution
over the non-BOS vocabulary is
\begin{equation}
\pi_\phi(v_t \mid v_{<t}) = \mathrm{softmax}\!\left(\mathbf{l}_t / \tau\right),
\end{equation}
with raw logits $\mathbf{l}_t\in\mathbb{R}^{|\mathcal{V}|-1}$ and sampling
temperature $\tau>0$.

\subsection{Batch Generation and Log-Probabilities}

Each training step performs a single batched forward pass that produces
$N$ independently sampled circuits in parallel. The log-probability of a
sequence $c=(v_1,\ldots,v_G)$ factorises autoregressively as
\begin{equation}
\log\pi_\phi(c) = \sum_{t=1}^{G}\log\pi_\phi(v_t \mid v_{<t}),
\end{equation}
with BOS prepended as the initial context token. Gradients flow through
this scalar in the buffer-weighted imitation loss
(Section~\ref{sec:loss}).

\section{KL Divergence Objective and Target Distributions}\label{sec:kl}

\subsection{KL Divergence Formula}

The Kullback--Leibler divergence $\KL(\mathrm{target}\,\|\,\mathrm{model})$ between target $q$ and
Born-rule distribution $p_c$ is
\begin{equation}
\KL(q\,\|\,p_c) = \sum_{x:\,q(x)>0} q(x)\log\frac{q(x)}{p_c(x)+\varepsilon},
\label{eq:kl_def}
\end{equation}
where $\varepsilon = 10^{-10}$ is a lower bound on the denominator for numerical stability. The sum runs
only over indices with $q(x)>0$, so a circuit pays no penalty for
allocating small probability to a basis state outside the target's
support. This asymmetric form is the standard QCBM objective; exact
state-vector evaluation of $p_c$ removes any estimation variance from
finite shots.

\subsection{Target Distribution Definitions}

Targets are defined on $n_s = 2^n$ basis states indexed by integer
$x\in\{0,\dots,n_s-1\}$ and normalised to sum to one.

\paragraph{Single-mode Gaussian.}
\begin{equation}
q(x)\propto \exp\!\left(-\frac{(x-n_s/2)^2}{2\sigma^2}\right),
\qquad \sigma = \alpha\,n_s,
\end{equation}
with $\alpha=0.20$ for $n=5$ (early/ablation runs) and $\alpha=0.10$ for $n\in\{10,15,20\}$ (Table~\ref{tab:continuous}).

\paragraph{Bimodal Gaussian.}
A symmetric two-peak distribution,
\begin{equation}
q(x)\propto \exp\!\left(-\frac{(x-c_1)^2}{2\sigma^2}\right)
         + \exp\!\left(-\frac{(x-c_2)^2}{2\sigma^2}\right),
\end{equation}
with $c_1=(2/7)n_s$, $c_2=(5/7)n_s$ and $\sigma=n_s/8$, following
Liu and Wang~\cite{liu2018}.

\paragraph{GHZ-state distribution.}
The computational-basis distribution of the $n$-qubit GHZ state
$(\ket{0}^{\otimes n}+\ket{1}^{\otimes n})/\sqrt{2}$: $q(0)=q(n_s-1)=1/2$, zero elsewhere; the support fraction is $2/n_s$.
In this work GHZ targets at $n\in\{5,10\}$ are evaluated.

\paragraph{Bars and Stripes (BAS).}
On an $\sqrt{n}\times\sqrt{n}$ grid a basis state is valid if and only
if its $\sqrt{n}\times\sqrt{n}$ image has constant rows or constant
columns. The number of valid patterns is
$|\mathrm{supp}(q_\mathrm{BAS})| = 2^{\sqrt{n}+1}-2$; the
$2\times 2$ and $3\times 3$ BAS targets evaluated in this work have 6 and 14 valid patterns.

\paragraph{Dicke-state distribution.}
The computational-basis distribution of the Dicke state
$D^{n}_{k}=\binom{n}{k}^{-1/2}\sum_{w(x)=k}\ket{x}$, where $w(x)$ is the Hamming weight of $x$:
$q(x)=\binom{n}{k}^{-1}$ if $w(x)=k$, zero elsewhere. In this work $D^{5}_{2}$ and $D^{10}_{5}$ are evaluated.

\paragraph{Exponential.}
$q(x)\propto \exp(-x/(0.25\,n_s))$, an asymmetric monotone-decreasing
target with full support; included to confirm that the method extends
beyond symmetric distributions.

\paragraph{Log-normal.}
$q(x)\propto t^{-1}\exp\!\big(-(\ln t-\mu)^2/2\sigma^2\big)$ with
$t=(x+1)/n_s$, $\mu=-0.7$ and $\sigma=0.5$; a right-skewed target with full
support, peaked at $t=e^{\mu-\sigma^2}\approx 0.39$.

\section{Training Loss}\label{sec:loss}

\subsection{Buffer-Weighted Imitation Loss}

Let $\mathcal{M} = \{(c_i, \KL(c_i))\}_{i=1}^{|\mathcal{M}|}$ be a mini-batch
drawn uniformly at random from the replay buffer. The loss is
\begin{equation}
\mathcal{L}_{\mathrm{imit}} = -\sum_{i=1}^{|\mathcal{M}|} w_i\,\cdot\,
   \frac{1}{G}\sum_{t=1}^{G}\log\pi_\phi(v_t^{(i)}\mid v_{<t}^{(i)})
   \;-\;\beta\cdot H_\phi(\mathcal{M}),
\label{eq:lm_loss_si}
\end{equation}
with weights
\begin{equation}
w_i = \frac{\exp(-\KL(c_i)/T_t)}{\sum_j\exp(-\KL(c_j)/T_t)},\qquad \sum_i w_i = 1,
\end{equation}
and policy entropy
\begin{equation}
H_\phi(\mathcal{M}) = \frac{1}{|\mathcal{M}|\,G}\sum_{i=1}^{|\mathcal{M}|}\sum_{t=1}^{G}
   \Bigl[-\sum_{v\in\mathcal{V}}\pi_\phi(v\mid v_{<t}^{(i)})\log\pi_\phi(v\mid v_{<t}^{(i)})\Bigr],
\end{equation}
the mean per-position entropy of the policy over the full vocabulary $\mathcal{V}$, evaluated on the teacher-forced prefixes of the buffer mini-batch.
Each buffer circuit is treated as a demonstration whose imitation
weight $w_i$ is monotonically decreasing in $\KL(c_i)$: lower-$\KL$
circuits dominate the loss. Because the weights depend on absolute
$\KL$ values (and not on within-batch rank), strong circuits found
early continue to receive non-trivial weight even after later batches
arrive, yielding training-time monotonicity that is absent under
rank-based schemes.

\subsection{Contrast with GRPO}\label{sec:supp_grpo}

Besides logit matching, the generative quantum eigensolver~\cite{nakaji2024}
reports a variant trained with Group Relative Policy Optimisation
(GRPO)~\cite{shao2024}, in which the advantage of circuit $c_i$ is its
reward normalised within the batch. We adopted
GRPO during initial prototyping and observed two characteristic
failure modes that motivated the switch to the buffer-weighted imitation loss. First,
when the reward landscape is approximately flat---as it is for the
first few hundred steps of distribution matching, where random
circuits cluster within a narrow KL band---the GRPO advantage signal
is dominated by noise, and the policy concentrates onto whichever
circuit happened to rank highest in recent batches. Second, once a
good circuit leaves the active batch (because the buffer continues
to refresh), it disappears from the advantage signal entirely, so
historical best circuits provide no continued gradient pressure. The
buffer-weighted imitation loss avoids both modes by anchoring the training
signal to absolute KL values across the buffer rather than ranks
within one batch.

\subsection{Entropy Regularisation}

The entropy bonus $\beta\cdot H_\phi$ counters the natural sharpening
of the softmax weights $w_i$ as the buffer's best KL improves. A sweep on the 5-qubit Gaussian target
(Section~\ref{sec:abl_beta}) gives a U-shape with its minimum at
$\beta=0.05$. Most cells of Table~\ref{tab:continuous} use the code default
$\beta=0.02$, and whether the optimum transfers to other qubit counts or
target families was not tested.

\subsection{Per-Step Training Procedure}

Each iteration executes the following loop:
\begin{enumerate}
  \item \textbf{Sample.} Draw $N$ circuits from $\pi_\phi$ at
        temperature $\tau_{\mathrm{train}}$.
  \item \textbf{Evaluate.} Compute $\KL(c_i)$ for each via exact CUDA-Q
        state-vector simulation.
  \item \textbf{Track.} If $\min_i\KL(c_i)<D^*_{\mathrm{KL,global}}$,
        save the corresponding token sequence as the new best.
  \item \textbf{Push to buffer.} Append all $N$ circuits to the buffer, re-sort it by
        ascending $\KL$, and keep the best $B_{\max}$.
  \item \textbf{Update temperature.}
        $T_t = \max(\tfrac12\,D^{\star}_{\mathrm{KL,buf}},\,T_{\min})$,
        the buffer's current best $\KL$.
  \item \textbf{Sample mini-batch.} If the buffer holds at least 50
        circuits, draw a mini-batch uniformly at random.
  \item \textbf{Gradient step.} Compute $\mathcal{L}_{\mathrm{imit}}$ and
        apply one AdamW update to $\phi$.
\end{enumerate}
Wall-clock per training step at $n=15$ on a single NVIDIA H200 GPU is a
median of $1.3\,\text{s}$ at $N=10$ and $1.6\,\text{s}$ at $N=20$, rising to
$3.2\,\text{s}$ at $N=100$ (training logs of Sec.~\ref{sec:res_nsamples}).

\section{Sorted Replay Buffer}\label{sec:buffer}

The replay buffer keeps the $B_{\max}$ lowest-$\KL$ circuits, sorted
by $\KL$, rather than acting as a first-in-first-out (FIFO) queue; this ensures that the mini-batches drawn for the
buffer-weighted imitation loss always come from the best
circuits found so far. Table~\ref{tab:buffer} summarises the buffer
mechanics.

\begin{table}[H]
\centering
\caption{Replay-buffer mechanics. Capacity, mini-batch size, and
warm-up threshold are listed in the hyperparameter catalogue
(Table~\ref{tab:hyperparams}).}
\label{tab:buffer}
\begin{tabular}{ll}
\toprule
Property & Behaviour \\
\midrule
Sort order             & Ascending by $\KL$ \\
Entry format           & (token sequence, $\KL$ score) \\
Eviction policy        & Drop highest-$\KL$ entries on overflow \\
Update                 & Append all $N$ new circuits, re-sort, truncate \\
Mini-batch sampling    & Uniform random, after warm-up threshold \\
\bottomrule
\end{tabular}
\end{table}

The buffer plays two complementary roles. First, it supplies a
\emph{curriculum via history}: early circuits are noisy and
high-$\KL$, later circuits are increasingly competitive, and the
imitation weights $w_i$ automatically shift emphasis as better
entries enter the buffer. Second, it provides \emph{stabilisation}:
the training signal is averaged over a much larger and more diverse
pool of high-quality circuits than any single sampled batch, so the
policy is insulated from the fluctuations that would otherwise
dominate at small per-step sample budgets.

\section{Best-Circuit Selection and Final Sampling}\label{sec:selection}

A greedy best-so-far tracker maintains
\begin{equation}
c^\star = \arg\min_{c,\;\mathrm{step}}\KL(c)
\end{equation}
across the entire training trajectory. Whenever the minimum $\KL$
of the current step strictly improves on the running best, the
corresponding token sequence is saved.

After $N_{\max}$ training steps the trained policy generates a final
batch of circuits at reduced temperature $\tau_{\mathrm{eval}}$ and
the reported $\KL$ is
\begin{equation}
D^*_{\mathrm{KL,final}}
   = \min\!\left(D^*_{\mathrm{KL,train}},\;
                 \min_{c\in\mathrm{final\;batch}}\KL(c)\right).
\end{equation}
The lower sampling temperature concentrates the policy on its
learned high-probability circuits, producing a denser batch of
candidate solutions than would be obtained at the training
temperature.

\section{Hyperparameter Summary}\label{sec:hyperparams}

We consolidate every hyperparameter touched in this work into two
tables. Table~\ref{tab:hyperparams} lists symbols and the ranges or
defaults used; Table~\ref{tab:per_experiment} reports per-experiment
settings to support reproducibility.

\begin{table}[H]
\centering
\caption{Full hyperparameter catalogue.}
\label{tab:hyperparams}
\begin{tabular}{lll}
\toprule
Symbol & Value(s) & Description \\
\midrule
$n$                       & 2--20                 & Number of qubits \\
$K$                       & 9 or 12 (per experiment, Table~\ref{tab:per_experiment}) & Log-spaced angle exponent \\
$G$                       & 8--50                 & Gate tokens per circuit \\
$N$                       & 10--100               & Circuits sampled per step \\
$L,\, d,\, n_h$           & $4,\,128,\,4$         & Transformer depth, width, heads \\
$N_{\max}$                & 1{,}500--8{,}000      & Total training steps \\
$B_{\max}$                & 1000                  & Replay buffer capacity \\
$|\mathcal{M}|$           & 64                    & Mini-batch size from buffer \\
$\beta$                   & 0.02 (0.05 for early small-$n$ runs) & Entropy regularisation \\
$T_{\min}$                & 0.01                  & Lower bound on the adaptive temperature \\
$\tau_{\mathrm{train}}$   & 1.0                   & Training sampling temperature \\
$\tau_{\mathrm{eval}}$    & 0.3                   & Evaluation sampling temperature \\
$N_{\mathrm{final}}$      & 512                   & Final-evaluation batch size \\
$\varepsilon$             & $10^{-10}$            & Lower bound on the $\KL$ denominator \\
\midrule
\multicolumn{3}{l}{\textit{Optimiser: AdamW, $\eta=3\times 10^{-4}$, weight decay $10^{-4}$, grad-norm clip $1.0$}} \\
\bottomrule
\end{tabular}
\end{table}

\begin{table}[H]
\centering
\caption{Per-experiment G-QCBM settings: gate tokens per circuit
$G$, circuits sampled per step $N$, and training steps. G-QCBM+KL and
G-QCBM+MMD share each row unless marked. Where G-QCBM+KL was run at several
$G$ for a target, the row lists the $G$ with the lowest $\KL$. Defaults: $K{=}9$,
$\beta{=}0.02$, transformer width/depth/heads $128/4/4$, AdamW with
learning rate $3\times10^{-4}$; some runs use $K{=}12$, $\beta$ up to
$0.10$ or a $384/6/8$ transformer. The Dicke and BAS $3{\times}3$
G-QCBM+KL runs use a fixed temperature $T{=}0.05$ in place of
Eq.~\eqref{eq:adaptive_T}. Per-run configurations are listed in the
code repository (\texttt{REPRODUCE.md}). The lower block lists the
V-QCBM baseline settings ($L_q$: V-QCBM layer count).}
\label{tab:per_experiment}
\begin{tabular}{lcccc}
\toprule
Target & $n$ & $G$ & $N$ & Steps \\
\midrule
\multicolumn{5}{l}{\textit{Table~\ref{tab:continuous}}} \\
Gaussian    & 10     & 30      & 30      & 4{,}000 \\
Gaussian    & 15     & 40      & 20      & 8{,}000 \\
Bimodal     & 10, 15 & 30      & 20      & 3{,}000 \\
Exponential & 10, 15 & 20, 30  & 20      & 3{,}000 \\
Log-normal  & 10, 15 & 30, 50  & 30, 20  & 4{,}000, 3{,}000 \\
All four    & 20     & 50      & 20      & multi-cycle$^{a}$ \\
\midrule
\multicolumn{5}{l}{\textit{Table~\ref{tab:discrete}}} \\
GHZ                & 5  & 20 & 50 & 3{,}000 \\
GHZ                & 10 & 30 & 30 & 4{,}000 \\
Dicke $D^{5}_{2}$  & 5  & 20 & 50 & 2{,}000 \\
Dicke $D^{10}_{5}$ & 10 & 30 & 30 & 4{,}000$^{b}$ \\
BAS $2{\times}2$   & 4  & 16 & 50 & 2{,}500 \\
BAS $3{\times}3$   & 9  & 40 & 50 & 4{,}000$^{c}$ \\
\midrule
\multicolumn{5}{l}{\textit{V-QCBM baselines: learning rate and training length}} \\
\multicolumn{2}{l}{Table~1, $n{\in}\{10,15,20\}$, +KL} & \multicolumn{3}{l}{$L_q{=}6/8/10$, lr $0.005$, $4{,}000$ steps, patience $300$} \\
\multicolumn{2}{l}{Table~1, $n{\in}\{10,15\}$, +MMD} & \multicolumn{3}{l}{$L_q{=}4$, lr $0.05$, $200$--$300$-step cycles, $15$--$20$ cycles} \\
\multicolumn{2}{l}{Table~1, $n{=}20$, +MMD} & \multicolumn{3}{l}{$L_q{=}10$, lr $0.1$, $20$-step cycles, patience $12$, $\le 10$ cycles} \\
\multicolumn{2}{l}{Table~2, +KL} & \multicolumn{3}{l}{lr $0.05$, $5{,}000$ steps$^{d}$ (GHZ-5: lr $0.1$, $2{,}000$ steps)} \\
\multicolumn{2}{l}{Table~2, +MMD} & \multicolumn{3}{l}{lr $0.1$, $5{,}000$ steps$^{d}$} \\
\midrule
\multicolumn{5}{p{0.9\linewidth}}{\footnotesize $^{a}$\,Methods~\ref{par:multicycle}; $1{,}500$-step cycles for +KL and $150$-step cycles for +MMD.
$^{b}$\,+KL stopped at step $3{,}000$ (last saved checkpoint).
$^{c}$\,+MMD: $N{=}20$, $1{,}500$ steps.
$^{d}$\,$10{,}000$ for GHZ-10, $D^{10}_{5}$ and BAS $3{\times}3$.} \\
\bottomrule
\end{tabular}
\end{table}

\section{Computational cost}\label{sec:complexity}

\paragraph{Per-step computational cost.}
\begin{itemize}
  \item Transformer forward pass for $N$ parallel sequences of length
        $G$: $\mathcal{O}(N\cdot G\cdot d^2)$.
  \item Quantum reward evaluation: $N$ exact state-vector simulations,
        each requiring $\mathcal{O}(2^n)$ memory and
        $\mathcal{O}(G\cdot 2^n)$ gate operations; this term dominates
        the wall-clock cost.
  \item Buffer sort and truncation:
        $\mathcal{O}((B_{\max}+N)\log B_{\max})$.
  \item AdamW update: $\mathcal{O}(L\cdot d^2)$ per weight tensor.
\end{itemize}

\paragraph{Total compute budget.}
The total number of quantum evaluations is
$N\cdot N_{\max} + N_{\mathrm{final}}$. For the longest single run
in this work ($n=15$ single-mode Gaussian, $N=20$,
$N_{\max}=8{,}000$, $N_{\mathrm{final}}=512$), this is approximately
$1.6\times 10^{5}$ state-vector simulations; the $n{=}20$ multi-cycle runs
are not included in this count.

\paragraph{Scaling limits.}
State-vector simulation needs $\mathcal{O}(2^n)$ memory and $\mathcal{O}(G\cdot 2^n)$ gate
operations per circuit, and exact $\KL$ or MMD needs all $2^n$ model probabilities at
every step, so the cost of exact training grows exponentially with $n$. At $n{=}20$ the
state vector itself occupies only 16\,MiB in double precision.
The transformer parameter count grows only through the vocabulary
embedding, which is $\mathcal{O}(n^2 K)$, and is sub-dominant for
$n\lesssim 50$. The largest systems we trained have $n{=}20$ qubits, on a single NVIDIA H200 GPU.
Much larger $n$ would require tensor-network simulation or a training objective that
can be estimated from measurement samples, such as MMD; we leave that extension to
future work.

\bigskip
\noindent\rule{\linewidth}{0.4pt}
\smallskip
\noindent\textit{This Supplementary Information accompanies the main text
``Generative Quantum Circuit Born Machines.'' All code is available at
\url{https://github.com/the-matter-lab/GQCBM}.}

{
\small
\bibliography{references}
\bibliographystyle{assets/plainnat}
}